\documentclass[preprint,12pt,authoryear]{elsarticle}

\usepackage{amsmath,amssymb,mathtools}
\usepackage{bm}
\usepackage{booktabs}
\usepackage{array}
\usepackage{physics}
\usepackage{placeins}
\usepackage[colorlinks=true,linkcolor=blue,citecolor=blue,urlcolor=blue]{hyperref}

\allowdisplaybreaks[4]
\graphicspath{{figures/}}

\journal{Soil Dynamics and Earthquake Engineering}

\begin{document}

\begin{frontmatter}

\title{Complete causal Green's tensor for an elastic half-space under a moving surface point load: Cagniard--de Hoop formulation and benchmark}

\author[1]{Shaoqian Hu\corref{cor1}}
\ead{hushaoqian@cug.edu.cn}
\author[2]{Xiaohuan Jiang}
\cortext[cor1]{Corresponding author. ORCID: 0000-0001-5250-4153.}

\affiliation[1]{organization={Hubei Subsurface Multi-scale Key Imaging Laboratory, School of Geophysics and Geomatics, China University of Geosciences},
            city={Wuhan},
            postcode={430074},
            country={China}}

\affiliation[2]{organization={School of Civil Engineering and Architecture, Wuhan Polytechnic University},
            city={Wuhan},
            postcode={430023},
            country={China}}

\begin{abstract}
Moving-load elastodynamic solutions in an elastic half-space are fundamental
to soil dynamics, transportation-induced ground vibration, and near-surface
seismology. Canonical 3-D Cagniard--de Hoop moving-load solutions treat only a
vertical surface force, whereas realistic loads also apply longitudinal and
lateral horizontal tractions that excite $SH$ waves. We derive the complete
$3\times3$ causal unit-step surface-force Green tensor $G_{jm}(\bm{x},t;c)$---the
displacement generated by a unit force switched on at $t=0$ and translated at
constant speed $c$ on a homogeneous isotropic elastic half-space (from which
arbitrary force histories follow by trajectory superposition of stationary
impulse responses). From the coupled $P$--$SV$--$SH$ Laplace--Fourier traction
system, the Cagniard--de Hoop method reduces all three source columns to five
time-domain wave families ($P$, $S_1$, $S_2$, $S\!-\!P$, and $SH$), together
with generalized all-speed moving-source pole residues and the continuous
$x_3\to0^+$ surface limit. The stationary ($c\to0$) limit agrees with the
Johnson tensor to $8.57\times10^{-10}$ and with the Kausel--Lamb surface step
response ($4.44\times10^{-16}$ $c=0$ wrapper consistency on the mixed block,
with $O(c)$ approach of the direct finite-$c$ solver; $6.1\times10^{-4}$
pre-Rayleigh and $4.3\times10^{-6}$ late tail on $G_{33}$). At finite speeds and buried receivers, all nine slots
close against numerical full-plane inversion of the transformed columns (median
relative error $2.67\times10^{-5}$ across 45 cases) and
against an independent frequency--wavenumber semi-analytic solver (SAM) with
causal delay-and-sum across subsonic ($M_S=0.25$), transonic ($M_S=1.2$), and
supersonic ($M_S=2.2$) speeds ($r\ge 0.9990$, relative $L_2$ misfit $0.12$--$4.72\%$
under matched $0.04$-s Gaussian low-pass filtering). At the exact free surface,
the unified Cauchy-principal-value formulation is independently verified by a
scalar $SH$ signed-curl oracle, with joint horizontal curl errors $\le 0.0030\%$
at the two tested nonzero speeds ($c/C_S=0.7,1.3$) under matched spatial
differencing. Soft-soil tests
($C_S=100$~m~s$^{-1}$, $\nu=0.25$--$0.45$) quantify band-limited
critical-speed amplification, opposite $\nu$-trends in vertical motion, and
borehole geometric depth decay and azimuthal focusing. Together, the analytical
formulation, verified solver, and archived benchmarks provide an analytically
complete homogeneous-half-space reference, verified numerically across all nine
buried-receiver channels and representative surface benchmarks, for calibrating
layered and damped moving-load elastodynamic models.
\end{abstract}


\end{frontmatter}

\section{Introduction}

Moving surface loads generate elastic waves across a wide spectrum of soil
dynamics, transportation engineering, and near-surface seismology problems.
High-speed trains, road vehicles, and footsteps exert not only normal vertical
forces but also longitudinal and lateral horizontal surface tractions through
acceleration, braking, suspension dynamics, and wheel--soil contact asymmetry
\citep[e.g.,][and reviews by \citealp{BeskouMuho2023a,BeskouMuho2023b}]{HungYang2001,Kouroussis2014}. In urban distributed acoustic
sensing (DAS) traffic monitoring, roadside fiber-optic cables primarily record
horizontal axial strain. Nevertheless, most physical forward models still rely
on quasi-static vertical Flamant--Boussinesq kernels
\citep{Lindsey2020,vandenEnde2023,Yuan2024}, omitting dynamic shear and $SH$
wave excitation---which are essential for multicomponent surface-wave
dispersion analysis \citep{HuLuoYao2020,LuoHu2022}---as well as critical
transonic amplification when vehicle speeds approach the low Rayleigh- and
shear-wave velocities of soft shallow soils ($M_S=c/C_S\gtrsim 1$). Analogous
moving vector tractions arise in natural surficial mass movements, including
landslides and debris flows \citep{Allstadt2013} as well as calving-induced
glacial earthquakes \citep{Ekstrom2003,Sergeant2016} whose horizontal
basal-shear forces often match or exceed the normal load, and in atmospheric
shock waves or sonic booms sweeping across the ground at transonic and
supersonic speeds \citep{GakenheimerMiklowitz1969}. Capturing the full wavefield radiated by
these sources requires a causal, three-component moving surface-force Green
tensor rather than a vertical-only kernel.

Analytic half-space elastodynamics has a long foundation in Lamb's problem
\citep{Lamb1904}, the Cagniard--de Hoop inversion framework
\citep{Cagniard1939,deHoop1960}, and the uniform stationary Green-function
formulation of \citet{Johnson1974} \citep[see also][]{EmamiEskandari2020}. Recent closed-form stationary extensions cover arbitrary Poisson's
ratios, including high-Poisson-ratio soft soils where complex Rayleigh roots
produce leaking modes \citep{FengZhang2018,HuJiang2024}. For moving loads,
however, the analytical literature has remained split between steady-state
and vertical-only transient solutions. Early moving line-load analyses
progressed from steady subsonic and supersonic regimes
\citep{Sneddon1951,ColeHuth1958} to transient startup \citep{Ang1960,Payton1967}
and non-uniform motion \citep{Freund1972,Freund1973}.

For three-dimensional
point loads, the stationary tangential problem was solved by \citet{Chao1960},
normal moving point loads by \citet{Lansing1966}, and steady-state normal and
tangential moving point loads by \citet{Eason1965} and
\citet{GeorgiadisLykotrafitis2001}; by construction, steady-state solutions
omit causal $t\ge 0$ initiation transients and body-wave front arrivals. More
recently, \citet{Yang2024} applied contour integration and the residue theorem
to obtain a Rayleigh-wave surface approximation for sub- and super-critical
harmonic moving loads (relying on material damping to regularize super-critical
speeds), while their formulation is restricted to vertical loads and omits
body-wave branch-cut contributions and interior receivers. Their critical
speeds are defined with respect to the Rayleigh-wave speed, whereas the
present work classifies speeds against the $P$- and $S$-wave speeds. In the
same journal, \citet{Taherraftar2026} recently treated transient wave
propagation in a transversely isotropic half-space under a moving vertical
point force at subsonic, transonic, and supersonic speeds; the present work
provides the isotropic counterpart with the complete $3\times3$ tensor,
including the horizontal-force columns and the $SH$ family that a
vertical-only formulation omits.

In the transient space--time domain, \citet{GakenheimerMiklowitz1969} solved
the traveling normal point load, \citet{BVK99} clarified the Cagniard--de Hoop
contours, branch cuts, and moving-source pole conditions, and
\citet{FengZhang2020} reduced that vertical column to closed-form algebraic
and elliptic expressions. Conversely, modern numerical and
wavenumber-integration solvers---spanning layered boundary-element and
thin-layer methods \citep{deBarrosLuco1994,Kausel2018} and recent
semi-analytic moving-load frameworks \citep{HuZhu2024,HuZhuYao2026}---can
treat arbitrary vector forces in layered viscoelastic media, yet their accuracy
depends sensitively on wavenumber truncation, frequency sampling, and shallow
source--receiver regularization. Two complementary gaps therefore remain:
(i) no direct analytic Cagniard--de Hoop $3\times 3$ moving point-force Green
tensor is available in the time domain (with explicit wavefronts, Mach cones,
and pole residues that avoid singular trajectory-superposition integrals), and
(ii) layered wavenumber-domain moving-source codes lack an exact,
all-component homogeneous-half-space benchmark.

Constructing the full $3\times 3$ moving surface-force tensor is not a simple
numerator substitution into the existing vertical-load formulas. While a
vertical surface force ($m=3$) excites only coupled in-plane $P/SV$ modes,
horizontal surface tractions ($m=1,2$) additionally excite an out-of-plane
$SH$ wave family that carries no Rayleigh denominator and contributes its own
moving-source pole residue. Carrying all three source columns from the
Laplace--Fourier traction system to an accurate time-domain solver further
requires consistent branch-cut continuation across subsonic, transonic, and
supersonic Mach regimes, shared-node contour quadrature to preserve strong
$P+SV+SH$ modal cancellation, exact supershear $S$-pole head detours, and a
conditioned $x_3\to 0^+$ limit for free-surface receivers where the mixed
tensor block becomes antisymmetric.

In this paper, we derive, implement, and verify the complete $3\times 3$ causal
unit-step surface-force Green tensor for a point load moving at constant speed
on the free surface of a homogeneous isotropic elastic half-space. Starting
from the coupled $P$--$SV$--$SH$ Laplace--Fourier traction system, we obtain
explicit transformed source columns for all three unit force directions and
reduce them via the Cagniard--de Hoop method to five time-domain wave families
($P$, $S_1$, $S_2$, $S\!-\!P$, and $SH$), together with generalized all-speed
moving-source pole residues and the continuous $x_3\to 0^+$ surface limit.
All nine tensor components are verified through a multi-layer validation
hierarchy spanning roundoff-level internal closure and stationary limits against
\citet{Johnson1974} ($8.57\times 10^{-10}$) and \citet{Kausel2013}
($4.44\times 10^{-16}$ on the surface mixed block; $6.1\times 10^{-4}$
pre-Rayleigh and $4.3\times 10^{-6}$ late tail on $G_{33}$). A 45-case
full-plane numerical Laplace--Fourier inversion of the transformed columns
covering subsonic ($c=1$), transonic ($c=6$), and supersonic ($c=9$) speeds
and behind-source geometry (median relative error $2.67\times 10^{-5}$), and a
nine-slot time-domain cross-code benchmark against the independent
frequency--wavenumber semi-analytic method (SAM) with causal delay-and-sum
\citep{HuZhuYao2026} across subsonic ($M_S=0.25$), transonic ($M_S=1.2$), and
supersonic ($M_S=2.2$) speeds ($r\ge 0.9990$, relative $L_2$ misfit
$0.12$--$4.72\%$ under matched $0.04$-s Gaussian low-pass filtering) complete the verification. To highlight the engineering and seismological
implications for soft soils and subsurface sensing, we further analyze the
parametric sensitivity of vertical and horizontal responses to Poisson's ratio
($\nu=0.25,0.35,0.45$ at $C_S=100$~m~s$^{-1}$) and critical-velocity
amplification across $M_S\in[0.1,2.0]$, together with receiver burial-depth
and azimuthal Doppler effects relevant to borehole seismometers, underground
DAS arrays, and buried infrastructure.

The remainder of the paper is organized as follows. Section~2 formulates the
moving-load boundary value problem and transformed $P$--$SV$--$SH$ traction
system; Section~3 derives the three transformed source columns and their
Cagniard--de Hoop reduction; Section~4 details the numerical stabilization,
exact surface limit, and sign conventions; Section~5 presents the full
verification hierarchy and all-speed SAM cross-code benchmark; Section~6
examines soft-soil Poisson's-ratio sensitivity, critical-velocity
amplification, and buried-receiver depth and azimuthal effects; and Section~7
summarizes the conclusions.

\section{Problem statement and transformed surface-traction system}

\subsection{Problem statement and notation}

\begin{figure}[htbp]
\centering
\includegraphics[width=0.96\textwidth]{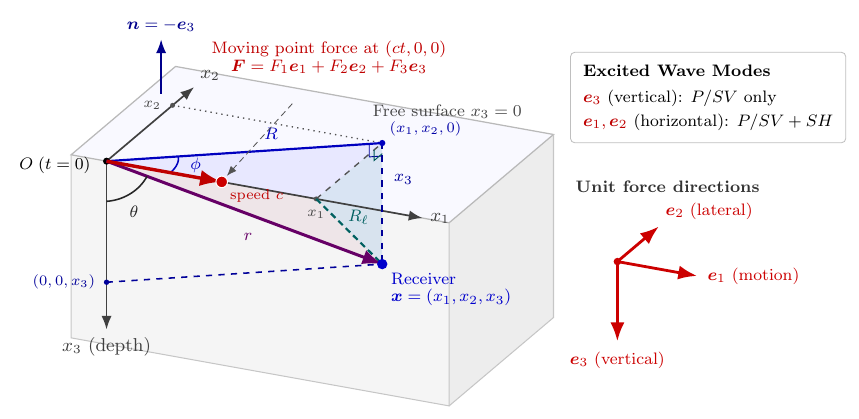}
\caption{Configuration of the moving surface-force problem on a homogeneous
isotropic elastic half-space ($x_3 \ge 0$, positive downward; outward surface
normal $\bm{n}=-\bm{e}_3$). A causal point force $\bm{F}=F_1\bm{e}_1+F_2\bm{e}_2+F_3\bm{e}_3$
starts at the origin at $t=0$ and moves along $+x_1$ at constant speed $c$.
The observation point $\bm{x}=(x_1,x_2,x_3)$ is parameterized by the
horizontal radius $R=\sqrt{x_1^2+x_2^2}$, the 3-D radius
$r=\sqrt{x_1^2+x_2^2+x_3^2}$, the transverse-depth distance
$R_\ell=\sqrt{x_2^2+x_3^2}$, the polar angle $\theta$, and the azimuth
$\phi\in(-\pi,\pi]$ ($\cos\phi=x_1/R$, $\sin\phi=x_2/R$).}
\label{fig:problem-geometry}
\end{figure}

We consider a homogeneous isotropic elastic half-space occupying $x_3 \ge 0$,
with wave speeds $C_P$ and $C_S$ and shear modulus $\mu$
(Fig.~\ref{fig:problem-geometry}). A point force travels on the free surface
$x_3=0$ in the $+x_1$ direction at constant speed $c$, starting from the
origin at $t=0$. The observation point is $\bm{x}=(x_1,x_2,x_3)$ with
$x_3 \ge 0$.

We use
\begin{align}
R &= \sqrt{x_1^2+x_2^2}, &
r &= \sqrt{x_1^2+x_2^2+x_3^2}, &
R_\ell &= \sqrt{x_2^2+x_3^2}, \\
\sin\theta &= \frac{R}{r}, &
\cos\theta &= \frac{x_3}{r}, &
\cos\phi &= \frac{x_1}{R}, \quad \sin\phi = \frac{x_2}{R},
\end{align}
which is the formula-consistent angle convention already used in the validated
vertical solver. We also write
\begin{equation}
k_\alpha = \frac{c}{C_P},
\qquad
k_\beta = \frac{c}{C_S}.
\end{equation}

The source direction is denoted by $m \in \{1,2,3\}$ and the receiver
component by $j \in \{1,2,3\}$. Throughout this paper, $G_{jm}(\bm{x},t;c)$
denotes the causal \emph{unit-step} moving-source displacement Green
tensor---the $j$-th displacement component generated by a unit Heaviside step
force in direction $\bm{e}_m$ switched on at the origin at $t=0$ and
translated at constant speed $c$ along $+x_1$. At a fixed receiver,
$\partial_t G_{jm}$ is the corresponding particle velocity, whereas the
stationary unit-impulse Green tensor $g^0_{jm}(\bm{x},t)$ satisfies
$(\partial_t+c\partial_{x_1})G_{jm}=g^0_{jm}$ (reducing to
$\partial_t G_{jm}=g^0_{jm}$ at $c=0$); arbitrary force histories $F(\tau)$
follow from trajectory superposition of $g^0_{jm}$
(cf.\ Section~4.3). All numerical benchmarks use consistent units
($\mathrm{km}$, $\mathrm{s}$, $\mathrm{g\,cm^{-3}}$, and
$\mu=\rho C_S^2$ in $\mathrm{GPa}$), under which $G_{jm}$ has units of
$\mathrm{km^{-1}\,GPa^{-1}} = 10^{-12}\mathrm{\,m\,N^{-1}}$ per unit step
force. Table~\ref{tab:nomenclature} summarizes the principal symbols used
throughout the paper.

\begin{table}[htbp]
\centering
\caption{Principal symbols, definitions, and consistent units ($\mathrm{km}$, $\mathrm{s}$, $\mathrm{g\,cm^{-3}}$, $\mathrm{GPa}$).}
\label{tab:nomenclature}
\scriptsize
\setlength{\tabcolsep}{3.5pt}
\begin{tabular}{lll}
\toprule
Symbol & Definition & Units \\
\midrule
$\bm{x}=(x_1,x_2,x_3)$ & Receiver coordinates ($x_3\ge 0$ downward) & km \\
$R, r, R_\ell$ & $\sqrt{x_1^2+x_2^2}$, $\sqrt{x_1^2+x_2^2+x_3^2}$, $\sqrt{x_2^2+x_3^2}$ & km \\
$\theta,\;\phi$ & Polar angle ($\cos\theta=x_3/r$), azimuth ($\cos\phi=x_1/R$) & rad \\
$C_P, C_S, C_R$ & $P$-, $S$-, and Rayleigh-wave speeds & km~s$^{-1}$ \\
$\rho, \mu, \nu$ & Density, shear modulus ($\rho C_S^2$), Poisson's ratio & g~cm$^{-3}$, GPa, -- \\
$c;\;M_P,M_S;\;k$ & Load speed; Mach ratios $c/C_P$, $c/C_S$; $C_P/C_S$ & km~s$^{-1}$; -- \\
$G_{jm},\;g^0_{jm}$ & Moving step displacement; stationary impulse tensor & km$^{-1}$GPa$^{-1}$; $\cdot$s$^{-1}$ \\
$s;\;(\alpha,\beta)$ & Laplace parameter; horizontal slowness vector & s$^{-1}$; s~km$^{-1}$ \\
$(p,q)$ & De Hoop slowness variables ($\alpha^2+\beta^2=p^2-q^2$) & s~km$^{-1}$ \\
$\eta\equiv\eta_\alpha,\;\zeta\equiv\eta_\beta$ & Vertical slownesses $\sqrt{C_{P,S}^{-2}+\alpha^2+\beta^2}$ & s~km$^{-1}$ \\
$\mathcal{R},\;\sigma$ & Rayleigh denominator in $(\alpha,\beta)$ and $(p,q)$ & s$^{4}$~km$^{-4}$ \\
$W$ & Moving-source denominator in $(p,q)$ (Appendix~A) & -- \\
$T_{\rm sub},\;T_{{\rm on},f};\;\sigma_g$ & Pole/Mach times; Gaussian filter width (Section~6) & s \\
\bottomrule
\end{tabular}
\end{table}

For a unit surface force in direction $\bm{e}_m$, the boundary traction may be
written in the causal moving-source form
\begin{align}
\sigma_{j3}(x_1,x_2,0,t)
&= -\delta_{jm}\,\delta(x_2)\delta(x_1-ct)H(t) \notag\\
&= -\frac{1}{c}\delta_{jm}\,\delta(x_2)\,
\delta\!\left(t-\frac{x_1}{c}\right)H(t),
\qquad j=1,2,3,
\label{eq:moving-source}
\end{align}
The half-space occupies $x_3\geq0$, so its outward unit normal at the surface
is $\bm n=-\bm e_3$ and the applied traction is
$t_j=\sigma_{jk}n_k=-\sigma_{j3}$. Thus the minus sign in
\eqref{eq:moving-source} represents a positive unit force in direction
$\bm e_m$.
The second delta-function form is used only for $c>0$.
Results labelled $c=0$ are evaluated directly from the stationary
\citet{Johnson1974} (buried) or \citet{Kausel2013} (free-surface) step tensor,
which agrees with the $c\to0^+$ limit of the moving solver rather than
dividing by $c$ in \eqref{eq:moving-source}.
This is the unit-resultant form specified by the published \citet{BVK99}
erratum \citep{BVK99Erratum}. The original paper used $-\mu\delta(t-x_1/c)$;
its displacement expressions must therefore be multiplied by $1/(\mu c)$ for a
unit force.
We keep both equivalent delta-function forms in \eqref{eq:moving-source} so
that this normalization remains explicit in the transformed derivation and
in stationary-reference comparisons.
Equation \eqref{eq:moving-source} therefore changes the source polarization,
but not the kinematic content of the moving load.

\subsection{Potential decomposition}

For a general surface traction, the displacement can be decomposed into
\begin{equation}
\bm{u}=\nabla \phi+\nabla \times (\chi \bm{e}_3)+\nabla \times \nabla \times (\psi \bm{e}_3),
\end{equation}
where $\phi$ is the $P$ potential, $\psi$ is the in-plane $SV$ potential, and
$\chi$ is the out-of-plane $SH$ potential.

After Laplace--Fourier transformation in $(t,x_1,x_2)$ with transform
variables $(s,\alpha,\beta)$, define the scaled modal amplitudes
$\bar A_\phi=sA_\phi$, $\bar B_{SV}=sB_{SV}$, and
$\bar C_{SH}=sC_{SH}$. The modal displacement vectors are then
\begin{equation}
\bm{u}^{P}=
\begin{bmatrix}
-i\alpha\\
-i\beta\\
-\eta
\end{bmatrix}\bar A_\phi,
\qquad
\bm{u}^{SV}=
\begin{bmatrix}
i\alpha\zeta\\
i\beta\zeta\\
\alpha^2+\beta^2
\end{bmatrix}\bar B_{SV},
\qquad
\bm{u}^{SH}=
\begin{bmatrix}
-i\beta\\
i\alpha\\
0
\end{bmatrix}\bar C_{SH},
\end{equation}
with
\begin{equation}
\eta = \sqrt{C_P^{-2}+\alpha^2+\beta^2},
\qquad
\zeta = \sqrt{C_S^{-2}+\alpha^2+\beta^2}.
\end{equation}

\subsection{Laplace--Fourier representation}

Following \citet{BVK99}, we work in a mixed Laplace--Fourier domain. Take the
Laplace parameter to be real and positive ($s>0$) so that the scaled slownesses
$(\alpha,\beta)=(k_1/s,k_2/s)$ remain real and every moving-source time
integral below converges uniformly on $(\alpha,\beta)\in\mathbb R^2$; the
resulting transform-domain response extends to complex $\Re\{s\}>0$ by
analytic continuation after spatial integration (equivalently, by retaining
real unscaled wavenumbers $k_1,k_2$ for complex $s$). For a field quantity
$f(x_1,x_2,x_3,t)$, define
\begin{equation}
\tilde f(\alpha,\beta,x_3,s)
=
\int_{-\infty}^{\infty}\int_{-\infty}^{\infty}\int_0^\infty
f(x_1,x_2,x_3,t)\,
e^{-s\left(t-i\alpha x_1-i\beta x_2\right)}
\dd{t}\dd{x_1}\dd{x_2},
\label{eq:laplace-fourier}
\end{equation}
with $s>0$, and inverse spatial transform
\begin{equation}
\hat f(\bm x,s) = \frac{s^2}{4\pi^2}\iint_{\mathbb R^2}\tilde f\,e^{-s(i\alpha x_1+i\beta x_2)}\dd\alpha\dd\beta.
\end{equation}
Substituting the moving traction~\eqref{eq:moving-source} into~\eqref{eq:laplace-fourier} yields
\begin{equation}
\tilde{\sigma}_{j3}(\alpha,\beta,0,s)
= -\delta_{jm}\int_0^\infty e^{-st(1-i\alpha c)}\dd t
= \frac{\delta_{jm}}{sc\,(i\alpha - c^{-1})},
\qquad c>0,\; s>0,
\end{equation}
where $|e^{-st(1-i\alpha c)}|=e^{-st}$ decays uniformly for all real $\alpha$.
The first $1/s$ arises from the Laplace transform of the switched-on moving
traction~\eqref{eq:moving-source}; scaling by $\mu s$ to form
$\bm T=\tilde{\bm\sigma}_3/(\mu s)$ supplies the second. Together they cancel
the $s^2$ spatial Jacobian in the inverse transform, leaving the
$s$-independent prefactor $1/(4\pi^2\mu c)$ and the characteristic
moving-source pole factor $(i\alpha-c^{-1})^{-1}$ in
equations~\eqref{eq:uhatP}--\eqref{eq:uhatSH}, with the outward-normal
traction sign ($t_j=-\sigma_{j3}$) carried consistently through the traction
matrix and pole denominator.

\subsection{Traction matrix}

At the free surface, the transformed traction balance becomes
\begin{equation}
\frac{1}{\mu s}
\begin{bmatrix}
\sigma_{13}\\
\sigma_{23}\\
\sigma_{33}
\end{bmatrix}
=
\begin{bmatrix}
2 i \alpha \eta & -i\alpha \gamma & i\beta\zeta\\
2 i \beta \eta & -i\beta \gamma & -i\alpha\zeta\\
\gamma & -2(\alpha^2+\beta^2)\zeta & 0
\end{bmatrix}
\begin{bmatrix}
\bar A_\phi\\
\bar B_{SV}\\
\bar C_{SH}
\end{bmatrix},
\label{eq:traction-matrix}
\end{equation}
where
\begin{equation}
\gamma = C_S^{-2}+2(\alpha^2+\beta^2).
\end{equation}

This traction system is also the source of the later validation hierarchy:
every numerical check used below can be read as testing either the exact
transformed columns derived from \eqref{eq:traction-matrix}, the reduced-family
implementation built from those columns, or the finite-speed external
benchmarks used to probe them.

Solving equation~(\ref{eq:traction-matrix}) for the scaled traction vector
$\bm{T}=\tilde{\bm\sigma}_3/(\mu s)=(T_1,T_2,T_3)^T$ gives
\begin{align}
\bar A_\phi &=
\frac{\gamma T_3 + 2 i \zeta(\alpha T_1+\beta T_2)}{\mathcal R}, \\
\bar B_{SV} &=
\frac{2\eta T_3 + i\gamma(\alpha T_1+\beta T_2)/(\alpha^2+\beta^2)}
{\mathcal R}, \\
\bar C_{SH} &=
\frac{i(\alpha T_2-\beta T_1)}
{(\alpha^2+\beta^2)\zeta},
\end{align}
with Rayleigh denominator
\begin{equation}
\mathcal R = \gamma^2 - 4\eta\zeta(\alpha^2+\beta^2).
\end{equation}

This already yields the main structural result: for the vertical source
$\bm{T}=\bm{e}_3$, the $SH$ branch vanishes identically, but for the
horizontal sources $\bm{e}_1$ and $\bm{e}_2$, it does not. Therefore the
arbitrary moving surface-force Green tensor cannot be obtained merely by
changing numerators in the old vertical-load $P/SV$ system. A separate $SH$
family is required.

\section{Transformed source columns and Cagniard--de Hoop reduction}
\label{sec:transformed-columns}

The transformed displacement field may now be written in the same structural
form as in \citet{BVK99}, but with source-direction-dependent columns. After
substituting the solved amplitudes into the modal displacement vectors, one
obtains
\begin{align}
\hat u_j^{P,(m)}(\bm{x},s)
&=
\frac{1}{4\pi^2\mu c}
\iint_{\mathbb R^2}
\frac{\mathcal N_j^{P,(m)}(\alpha,\beta)}
{\mathcal R(\alpha,\beta)\,(i\alpha-c^{-1})}
e^{-s(\eta x_3+i\alpha x_1+i\beta x_2)}
\dd{\alpha}\dd{\beta},
\label{eq:uhatP}
\\
\hat u_j^{SV,(m)}(\bm{x},s)
&=
\frac{1}{4\pi^2\mu c}
\iint_{\mathbb R^2}
\frac{\mathcal N_j^{SV,(m)}(\alpha,\beta)}
{\mathcal R(\alpha,\beta)\,(i\alpha-c^{-1})}
e^{-s(\zeta x_3+i\alpha x_1+i\beta x_2)}
\dd{\alpha}\dd{\beta},
\label{eq:uhatSV}
\\
\hat u_j^{SH,(m)}(\bm{x},s)
&=
\frac{1}{4\pi^2\mu c}
\iint_{\mathbb R^2}
\frac{\mathcal N_j^{SH,(m)}(\alpha,\beta)}
{i\alpha-c^{-1}}
e^{-s(\zeta x_3+i\alpha x_1+i\beta x_2)}
\dd{\alpha}\dd{\beta}.
\label{eq:uhatSH}
\end{align}
Equations \eqref{eq:uhatP}--\eqref{eq:uhatSH} separate the in-plane and
out-of-plane branches: $P$ and $SV$ are coupled through the Rayleigh
denominator $\mathcal R$, whereas $SH$ is driven directly by the traction
system and carries no Rayleigh denominator. Consequently, the horizontal
columns ($m=1,2$) must be derived, reduced, and validated alongside the
vertical column ($m=3$) on equal footing.

\subsection{Vertical source}

For $m=3$ ($\bm T=\bm e_3$), solving the traction system gives $\bar A_\phi=\gamma/\mathcal R$, $\bar B_{SV}=2\eta/\mathcal R$, and $\bar C_{SH}=0$, so the transformed source columns are
\begin{align}
\mathcal N^{P,(3)} &=
\begin{bmatrix}
-i\alpha\gamma\\
-i\beta\gamma\\
-\eta\gamma
\end{bmatrix},
&
\mathcal N^{SV,(3)} &=
\begin{bmatrix}
2i\alpha\eta\zeta\\
2i\beta\eta\zeta\\
2(\alpha^2+\beta^2)\eta
\end{bmatrix},
&
\mathcal N^{SH,(3)} &=
\begin{bmatrix}
0\\
0\\
0
\end{bmatrix}.
\end{align}
For $m=3$, the $SH$ column vanishes identically and the $P/SV$ columns
reproduce the classical vertical moving-load formulation. Presenting
$\mathcal N^{P,(3)}$ and $\mathcal N^{SV,(3)}$ alongside the horizontal
columns below also displays the transform-level mixed-index reciprocity
identities ($\mathcal N_3^{P,(1)}=-\mathcal N_1^{SV,(3)}$ and
$\mathcal N_3^{SV,(1)}=-\mathcal N_1^{P,(3)}$).

\subsection{Horizontal sources}

For $m=1$ and $m=2$, the transformed in-plane columns are
\begin{align}
\mathcal N^{P,(1)} &=
\begin{bmatrix}
2\alpha^2\zeta\\
2\alpha\beta\zeta\\
-2 i \alpha \eta \zeta
\end{bmatrix},
&
\mathcal N^{P,(2)} &=
\begin{bmatrix}
2\alpha\beta\zeta\\
2\beta^2\zeta\\
-2 i \beta \eta \zeta
\end{bmatrix},
\end{align}
\begin{align}
\mathcal N^{SV,(1)} &=
\begin{bmatrix}
-\dfrac{\alpha^2\zeta\gamma}{\alpha^2+\beta^2}\\
-\dfrac{\alpha\beta\zeta\gamma}{\alpha^2+\beta^2}\\
i\alpha\gamma
\end{bmatrix},
&
\mathcal N^{SV,(2)} &=
\begin{bmatrix}
-\dfrac{\alpha\beta\zeta\gamma}{\alpha^2+\beta^2}\\
-\dfrac{\beta^2\zeta\gamma}{\alpha^2+\beta^2}\\
i\beta\gamma
\end{bmatrix},
\end{align}
and the additional horizontal $SH$ columns are
\begin{align}
\mathcal N^{SH,(1)} &=
\frac{1}{(\alpha^2+\beta^2)\zeta}
\begin{bmatrix}
-\beta^2\\
\alpha\beta\\
0
\end{bmatrix},
&
\mathcal N^{SH,(2)} &=
\frac{1}{(\alpha^2+\beta^2)\zeta}
\begin{bmatrix}
\alpha\beta\\
-\alpha^2\\
0
\end{bmatrix}.
\end{align}

These horizontal columns complete the transformed source-column system. They
show explicitly that the two horizontal source directions inherit the same
Rayleigh-coupled $P/SV$ structure as the vertical column while also generating
a separate $SH$ branch. The pair $\bm e_1,\bm e_2$ therefore completes the
source-side tensor construction rather than merely perturbing the vertical
case. They were checked both symbolically and numerically against the traction
system. In the present implementation, the symbolic residuals vanish
identically and the numerical residuals are at roundoff level.

\subsection{De Hoop variables and Cagniard path}

Let $\phi\in(-\pi,\pi]$ denote the receiver azimuth defined by
$\cos\phi=x_1/R$ and $\sin\phi=x_2/R$. Following
\citet{BVK99}, introduce the De Hoop map
\begin{equation}
i\alpha = q\cos\phi - ip\sin\phi,
\qquad
i\beta = q\sin\phi + ip\cos\phi.
\label{eq:dehoop-map}
\end{equation}
Here $q$ is aligned with the horizontal source--receiver projection and is
continued along the Cagniard path, whereas the real half-range variable $p$
is transverse to it. In particular, equation~\eqref{eq:dehoop-map} implies
$\alpha^2+\beta^2=p^2-q^2$, which gives the Appendix-B convention
$\eta_f=\sqrt{C_f^{-2}+p^2-q^2}$. This identity also distinguishes the
reduced Johnson variables from the unreduced horizontal Fourier variables. The
transformed exponentials are then expressed through the phase functions
$\eta x_3 + Rq$ and $\zeta x_3 + Rq$ (since $i\alpha x_1+i\beta x_2=Rq$ with
$R=\sqrt{x_1^2+x_2^2}=r\sin\theta$), which are deformed to the real time axis
by imposing the Cagniard condition (real positive phase, $\Im=0$)
\begin{equation}
\eta x_3 + Rq = t
\qquad \text{or} \qquad
\zeta x_3 + Rq = t,
\label{eq:cagniard-condition}
\end{equation}
depending on whether the relevant branch is dilatational or equivoluminal.

For the vertical branch, solving equation~\eqref{eq:cagniard-condition} yields
the same reduced arrival variables as in \citet{FengZhang2020}:
\begin{align}
T_P &= \frac{C_P t}{r}, &
T_S &= \frac{C_S t}{r}, \\
p_P(t) &= C_P^{-1}\sqrt{T_P^2-1}, &
p_S(t) &= C_S^{-1}\sqrt{T_S^2-1},
\end{align}
with the associated Cagniard trajectories
\begin{align}
q_P(t,p) &=
\frac{t}{r}\sin\theta
+ i\sqrt{p_P^2(t)-p^2}\cos\theta,
\\
q_S(t,p) &=
\frac{t}{r}\sin\theta
+ i\sqrt{p_S^2(t)-p^2}\cos\theta.
\end{align}

\subsection{Branch conventions and pole activation}

\begin{figure}[t]
\centering
\includegraphics[width=\textwidth]{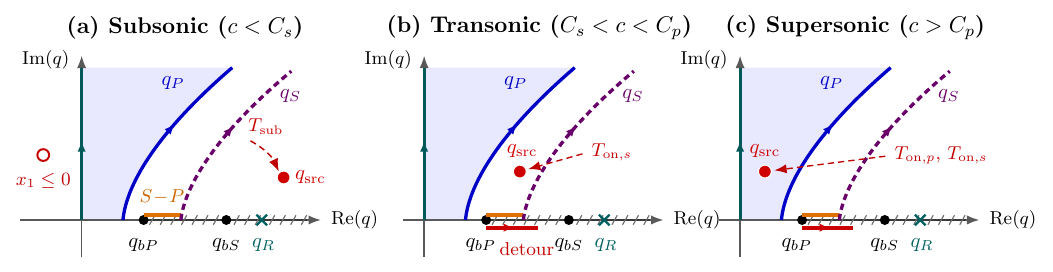}
\caption{Schematic of the complex $q$-plane at fixed transverse slowness $p$
across the three load-speed regimes. The original Fourier contour along the
positive imaginary axis (teal arrow) is deformed rightward onto the solid blue
$q_P$ and dashed violet $q_S$ Cagniard contours; the light-blue shaded area
indicates the Cauchy deformation domain for $P$ (analogously extending to $q_S$
for $S$). Branch points $q_{bP}=\sqrt{C_P^{-2}+p^2}$ and
$q_{bS}=\sqrt{C_S^{-2}+p^2}$ (black dots) and the Rayleigh pole
$q_R=\sqrt{C_R^{-2}+p^2}$ (teal cross) lie on the positive real axis with
hatched outward branch cuts. For buried receivers ($x_3>0$), $q_P$ and $q_S$
leave the real axis at $q_{bP}\sin\theta$ and $q_{bS}\sin\theta$ (strictly left
of the branch points), with the post-critical $S\!-\!P$ upper-lip segment
$[q_{bP},\,q_{bS}\sin\theta]$ shown in orange. The moving-source pole
$q_{\rm src}=(c\cos\phi)^{-1}+ip\tan\phi$ lies in the left half-plane and is
never crossed when $x_1\le 0$ (open red circle in panel~a). For $x_1>0$ (solid
red dot), increasing speed shifts $q_{\rm src}$ leftward: (a)~subsonic
($c<C_S$), crossed after $T_{\rm sub}=r^2/(cx_1)$; (b)~transonic
($C_S<c<C_P$), activating the $S$ Mach-cone onset $T_{{\rm on},s}$ and the
supershear $S$-pole head detour on the lower $P$-branch lip (red arrow,
$\eta=-i|\eta|$, where $SH$ has no $P$ cut and vanishes); and (c)~supersonic
($c>C_P$), activating both $P$ and $S$ Mach-cone onsets
($T_{{\rm on},p},\,T_{{\rm on},s}$) alongside the $S$-pole head detour.}
\label{fig:cagniard-complex-q}
\end{figure}

All square roots are obtained by continuation from the positive real Laplace
parameter, with non-negative real part; on a cut, the limiting value is taken
from the deformed causal contour. The receiver azimuth $\phi\in(-\pi,\pi]$ is always determined over all four
quadrants from $(\cos\phi,\sin\phi)=(x_1/R,x_2/R)$, rather than from the
principal-branch $\arctan(x_2/x_1)$.
Pole residues are added only when the contour deformation sweeps across the
corresponding pole (Fig.~\ref{fig:cagniard-complex-q}). For off-axis receivers
($R>0$) with $x_1\ne 0$, the moving-source pole sits at
$q_{\rm src}(p)=(c\cos\phi)^{-1}+ip\tan\phi$: for behind-source receivers
($x_1<0$, $\cos\phi<0$) it lies in the left half-plane and is never crossed,
whereas at exact abeam points ($x_1=0$, $R>0$, $\cos\phi=0$) the source factor
$i\alpha-c^{-1}=-ip\sin\phi-c^{-1}$ is independent of $q$, so analytically
there is no finite $q$-pole and the $\sec\phi/\tan\phi$ forms admit a
nonsingular Cartesian limit (the vertical axis $R=0$, $x_3>0$ likewise admits
a nonsingular Cartesian representation, while the source origin $R=0,x_3=0$ is
excluded). In the archived MATLAB solver, the finite-speed buried De Hoop routines (and
exact-surface contour slots) are parameterized on $x_1\ne 0$:
\texttt{moving\_force\_response} validates physical inputs, rejects $x_3<0$,
routes $x_3=0$ to the free-surface evaluator (whose optional mixed Volterra
path also guards against on-track source-passage coincidence when $x_2=0$ and
$t\ge x_1/c$), raises \texttt{AbeamUnsupported} at buried $x_1=0$ ($c>0$) so
callers take the symmetric limit $x_1\to 0^\pm$ externally, and mirrors
$x_2<0$ to the canonical half-plane $x_2\ge 0$ for all three source directions
on both buried and free-surface paths via $D=\mathrm{diag}(1,-1,1)$.

For $x_1>0$, increasing speed shifts
$q_{\rm src}(p)=(c\cos\phi)^{-1}+ip\tan\phi$ leftward at fixed imaginary part
$p\tan\phi$, crossing the deformed $S$ and $P$ Cagniard contours across the
subsonic, transonic, and supersonic regimes (for $p\ne 0$ and generic azimuth,
$q_{\rm src}$ crosses the deformed contours rather than passing through the
real branch points). In particular, the subsonic moving-source
pole turns on at $T_{\rm sub}=r^2/(cx_1)$ only for $c>0$ and $x_1>0$, and is
identically absent for $x_1\le 0$. At a finite internal contour crossing
($t=T_{\rm sub}$), exact evaluation uses $H(0)=1/2$ together with the
symmetric two-sided contour limit; by contrast, a Mach-cone tangency front
($t=T_{{\rm on},f}$ when $r^2/x_1^2<c^2/C_f^2$) carries an integrable
inverse-square-root divergence that is not assigned a finite pointwise value
by $H(0)=1/2$ and is handled in band-limited comparisons via finite-width
filtering or cell integration. These rules are applied to the combined
P--SV--SH transformed columns before components are extracted, avoiding
independent componentwise branch choices.
In the post-critical regime, the same continuation also generates the
post-critical $S_2$ and diffracted $S\!-\!P$ segments familiar from the
vertical-load formulas. Thus the horizontal tensor extension inherits the
branch geometry of the validated vertical solver, but with different
source-direction numerators.

\subsection{Wave-family split}

The reference vertical solver is written as a Johnson-style split into
\begin{equation}
u_j=u_j^{P}+u_j^{S_1}+u_j^{S_2}+u_j^{S-P},
\end{equation}
with separate contour and pole parts where appropriate. The horizontal tensor
extension preserves that same structure for the in-plane families and adds a
separate $SH$ branch:
\begin{equation}
u_j^{(m)}=
u_j^{P,(m)}+u_j^{S_1,(m)}+u_j^{S_2,(m)}+u_j^{S-P,(m)}+u_j^{SH,(m)}.
\end{equation}

At the level of explicit contour formulas, the in-plane reduction keeps the
same denominators and arrival structure as in the vertical case, with
$\eta_\alpha\equiv\eta$, $\eta_\beta\equiv\zeta$, Rayleigh denominator
$\sigma=(C_S^{-2}+2p^2-2q^2)^2-4\eta_\alpha\eta_\beta(p^2-q^2)$, and
moving-source factor $W$ (all listed explicitly in Appendix~A). The source
direction enters only through the numerators. For example, the $P$-family
contour contribution takes the form
\begin{equation}
u_j^{P,(m)}(t)
=
\frac{1}{\pi^2\mu r}
\int_0^{p_P(t)}
H(T_P-1)\,
\Re\!\left[
\frac{\eta_\alpha E_j^{P,(m)}(p,q)}
{W\,\sigma\,\sqrt{p_P^2(t)-p^2}}
\right]_{q=q_P(t,p)}
\dd p,
\label{eq:generic-P-contour}
\end{equation}
and the $S_1$ family has the analogous $SV$-type structure with
$E_j^{S,(m)}$. The $S_2$ and $S\!-\!P$ families arise from the continuation of
the $SV$ branch beyond the first critical segment. The $SH$ family has no
Rayleigh denominator. Its contour term is present for horizontal sources, and
its transformed column also contributes to the subsonic source-pole residue
derived in Appendix~B. For $m=3$, the generic kernels
$E_j^{P,(m)}$ and $E_j^{S,(m)}$ reduce exactly to the validated vertical
Johnson/Feng--Zhang kernels.

\subsection{Transform-domain family verification}

The reduced-variable representation provides a direct verification bridge
between the Laplace--Fourier derivation and the time-domain solver. Each
reduced wave family reconstructed from the transformed source columns matches
the corresponding family evaluated by the time-domain implementation to
roundoff. This family-by-family transform-domain verification was confirmed
separately for $P$, $S_1$, $S_2$, $S\!-\!P$, and $SH$; for all anchored
horizontal cases, the combined total $P + S_1 + S_2 + S\!-\!P + SH$ matches
the full time-domain evaluation to roundoff in both time samples and
Laplace-transformed totals.

\section{Numerical implementation, surface limit, and sign conventions}

\subsection{Full-tensor solver architecture}

The time-domain solver is organized through a unified unit-source dispatcher:
\begin{enumerate}
\item the vertical source column ($m=3$) evaluates the corrected dimensional
Cagniard--de Hoop vertical-load solver, which reproduces the classical
moving-load reference waveforms;
\item the two horizontal source columns ($m=1,2$) evaluate the Johnson-variable
$P$, $S_1$, $S_2$, and $S\!-\!P$ contours together with the separate $SH$
contour branch and the generalized all-speed moving-source pole assembly;
\item arbitrary vector surface forces $\bm{F}=(F_1,F_2,F_3)^T$ are assembled by
linear superposition under a single unified $x_3\ge 0$ downward coordinate
convention.
\end{enumerate}

\subsection{Numerical difficulties and stabilization}

The time-domain formulas are analytic, but their direct numerical evaluation
is not routine. Four difficulties occur simultaneously. First, the square
roots defining $\eta_\alpha$ and $\eta_\beta$ change character at the $P$ and
$S$ wavefronts, so an unconstrained complex square root can switch sheets when
a contour approaches a branch point. We enforce the causal continuation from
$\Re(\eta_f)>0$ and use the same branch convention in every wave family.
Secondly, the moving-source pole can cross a Cagniard contour. At an interior
crossing the raw contour density is singular although the physical total has a
finite two-sided limit. We therefore evaluate the contour immediately on both
sides of the crossing, average the limits, and assign half weight to a pole at
its exact onset, consistently with $H(0)=1/2$. For subsonic motion with
$x_1>0$, the source-pole term is evaluated directly from the Cagniard residue
given in Appendix~B rather than inferred from a componentwise continuation.

Thirdly, the horizontal $P$, $SV$, and $SH$ contour terms can be much larger
than their sum. Integrating them independently allows adaptive quadrature
errors to survive the physical cancellation. Introducing the angular
change of variables $p=p_P(t)\sin\xi$ on the $P$ contour (so
$\dd p/\sqrt{p_P^2-p^2}=\dd\xi$) and $p=p_S(t)\sin\xi$ on the $S_1$ and $SH$
contours (so $\dd p/\sqrt{p_S^2-p^2}=\dd\xi$), all three families map onto the
common interval $\xi\in[0,\pi/2]$ without endpoint square-root singularities.
We therefore form
\begin{equation}
 I_{P+SV+SH}=\int_0^{\pi/2}
 \left[K_P(\xi)+K_{SV}(\xi)+K_{SH}(\xi)\right] \,\mathrm d\xi
 \label{eq:shared-node-quadrature}
\end{equation}
at identical quadrature nodes and integrate only the combined density, where
\begin{align}
K_P(\xi) &= \frac{H(T_P-1)}{\pi^2\mu r}\,\Re\!\left[\frac{\eta_\alpha E_j^{P,(m)}(p,q)}{W\,\sigma}\right]_{p=p_P\sin\xi,\;q=q_P(t,p)}, \notag\\
K_{SV}(\xi) &= \frac{H(T_S-1)}{\pi^2\mu r}\,\Re\!\left[\frac{\eta_\beta E_j^{S,(m)}(p,q)}{W\,\sigma}\right]_{p=p_S\sin\xi,\;q=q_S(t,p)}, \notag\\
K_{SH}(\xi) &= \frac{H(T_S-1)}{\pi^2\mu r}\,\Re\!\left[\frac{\eta_\beta E_j^{SH,(m)}(p,q)}{W}\right]_{p=p_S\sin\xi,\;q=q_S(t,p)},
\end{align}
using the horizontal reduced numerators $E_j^{P,(m)},E_j^{S,(m)},E_j^{SH,(m)}$
listed in Appendix~B. The
$S_2$ and $S\!-\!P$ continuations are then added on their own intervals. This
shared-node summation is essential near passage events and in the late-time
tail, where separately converged modal integrals need not yield a converged
total.

Finally, the horizontal transformed columns have a direction-dependent but
integrable limit at $(\alpha,\beta)=(0,0)$. A single Cartesian value is not a
valid representation of the origin cell. The full-plane benchmark replaces it
by the symmetric-cell angular moments
\begin{equation}
 \langle\cos^2\vartheta\rangle
 =\langle\sin^2\vartheta\rangle=\tfrac12,
 \qquad
 \langle\sin\vartheta\cos\vartheta\rangle=0.
 \label{eq:origin-cell-average}
\end{equation}
At an exact free-surface endpoint, individual $S_2$ and $S\!-\!P$ allocations
are also cancellation-sensitive; quantitative surface results use the smooth
$x_3\to0^+$ limit and compare their combined contribution. All adaptive
contour integrations use relative and absolute tolerances together, while the
independent Fourier check is evaluated under transform-box refinement against
an arrival-split numerical Laplace transform of the time-domain response so
wavefront and Mach-cone singularities do not degrade the comparison.

\subsection{Exact surface-to-surface limit}

When the source and receiver are both on the free surface, the physical tensor
is defined by the causal one-sided limit
\begin{equation}
G^{\rm surf}_{jm}(x_1,x_2,t;c)
=\lim_{x_3\to0^+}G_{jm}(x_1,x_2,x_3,t;c).
\label{eq:surface-limit-definition}
\end{equation}
Put $\kappa=(\alpha^2+\beta^2)^{1/2}$ and introduce the longitudinal and
transverse surface vectors
\begin{equation}
 \bm l=\kappa^{-1}(\alpha,\beta,0)^T,\qquad
 \bm t=\kappa^{-1}(-\beta,\alpha,0)^T,
\end{equation}
with their continuous angular average used at $\kappa=0$. In the ordered
basis $(\bm l,\bm t,\bm e_3)$, direct inversion of
equation~\eqref{eq:traction-matrix} gives the complete surface compliance
\begin{equation}
\boxed{
\bm H_{LTV}=
\begin{bmatrix}
-C_S^{-2}\zeta/\mathcal R & 0 &
-i\kappa(\gamma-2\eta\zeta)/\mathcal R\\[0.6em]
0&-1/\zeta&0\\[0.6em]
i\kappa(\gamma-2\eta\zeta)/\mathcal R&0&
-C_S^{-2}\eta/\mathcal R
\end{bmatrix}.}
\label{eq:surface-compliance-LTV}
\end{equation}
The Cartesian compliance is
$\bm H_{123}=\bm Q\bm H_{LTV}\bm Q^T$, where
$\bm Q=[\bm l\ \bm t\ \bm e_3]$. Consequently, the complete transformed
surface-to-surface Green tensor for a unit force in direction $m$ and $c>0$
is
\begin{equation}
 \widehat{\bm G}^{\rm surf}_m
 =\frac{1}{4\pi^2\mu c}\iint_{\mathbb R^2}
 \frac{\bm H_{123}(\alpha,\beta)\bm e_m}
 {i\alpha-c^{-1}}
 e^{-s(i\alpha x_1+i\beta x_2)}\dd\alpha\dd\beta .
\label{eq:surface-complete-transform}
\end{equation}
Equations~\eqref{eq:surface-compliance-LTV} and
\eqref{eq:surface-complete-transform} include all nine source--receiver
components. Their longitudinal--vertical entries have opposite signs before
inversion, which is the origin of the mixed-block antisymmetry below.

For $R=(x_1^2+x_2^2)^{1/2}>0$, the Cagniard trajectories reduce to
$q=t/R$. More importantly, the two continuation pieces conventionally called
$S_2$ and $S\!-\!P$ become one invariant surface block. Writing
$\tau=t/R$, $p_P=(\tau^2-C_P^{-2})^{1/2}$, and
$p_S=(\tau^2-C_S^{-2})^{1/2}$, the combined contribution is
\begin{equation}
u_{jm}^{\rm sec}(t)
=-\frac{H(\tau-C_P^{-1})}{\pi^2\mu R}
\int_{p_-(\tau)}^{p_P(\tau)}
\Im\!\left[
\frac{E_j^{S,(m)}(p,\tau)}{W(p,\tau)\sigma(p,\tau)}
\right]\dd p,
\label{eq:surface-secondary-combined}
\end{equation}
where $p_-=0$ for $C_P^{-1}<\tau<C_S^{-1}$ and
$p_-=p_S$ for $\tau\ge C_S^{-1}$. At $x_3=0$,
$\eta_\beta=(p^2-p_S^2+i0)^{1/2}$ cancels the corresponding Cagniard
Jacobian, proving equation~\eqref{eq:surface-secondary-combined} on both sides
of the direct $S$ arrival. Thus the separate $S_2$ and $S\!-\!P$ values are
surface partitioning quantities; only their continuous sum is invariant.

The full surface response is consequently evaluated as
\begin{equation}
G^{\rm surf}_{jm}
=u^{P+S_1+SH}_{jm}+u^{\rm sec}_{jm}
+u^{P\ell}_{jm}+u^{S\ell}_{jm}+u^{S-P\ell}_{jm},
\label{eq:surface-total}
\end{equation}
with the pole residues taken after the same one-sided limit. For an off-axis
subsonic receiver, the source-pole variables simplify to
\begin{equation}
T_{\rm sub}=\frac{R^2}{cx_1},\qquad
\alpha_\ell=-\frac{i}{c},\qquad
\beta_\ell=-i\frac{t-x_1/c}{x_2}.
\end{equation}
On $x_2=0$, odd mirror-parity components vanish and even components are defined
by the symmetric $x_2\to0$ limit. At $(x_1,x_2)=(ct,0)$, the point-force
Green tensor is distributionally singular and must not be assigned a finite
pointwise value. The complete transformed compliance, pole cases, and axial
limit are given in the accompanying surface-to-surface technical note
(Supplementary Material, \texttt{docs/surface\_surface\_note.pdf} in the
reproducibility archive).

This exact surface formulation has a particularly useful external limit.
As $c\to0^+$, the moving step load becomes the suddenly applied stationary
surface point load of Lamb's problem. The complete limiting tensor can
therefore be compared with the bundled Kausel solution. At receiver azimuth
$\phi$, its horizontal block is
$U_{rx}\bm e_r\bm e_r^T+U_{tx}\bm e_\theta\bm e_\theta^T$, its vertical
entry is $U_{zz}$, and its mixed blocks are $+U_{rz}\bm e_r$ and
$-U_{rz}\bm e_r^T$. The mixed signs must be transformed when the code and
Kausel use different vertical load/traction conventions. We consequently
report the exact stationary comparison separately from the finite-$c$
approach-to-zero conditioning test and exclude the singular Rayleigh sample
from the primary norm.

For the four mixed entries, the transformed compliance further gives the
exact identity $G^{\rm surf}_{3h}=-G^{\rm surf}_{h3}$, $h=1,2$. This removes
the inconsistent independent horizontal-source reduction. As an optional
cross-check of the direct Cauchy principal-value surface evaluator that retains
the Rayleigh residue and avoids inverse-$c$ cancellation, an equivalent
Volterra representation is obtained from causality. Let
$\bm S(\bm x,t)=\bm G^{\rm surf}(\bm x,t;0)$ denote the stationary Lamb step
tensor and $\bm g=\partial_t\bm S$ its impulse tensor. Superposition over the
moving source history gives
\begin{equation}
 \bm G^{\rm surf}(\bm x,t;c)
 =\int_0^t\bm g(\bm x-c\tau\bm e_1,t-\tau)\dd\tau.
\label{eq:surface-duhamel-main}
\end{equation}
Since
$\frac{\dd}{\dd\tau}\bm S(\bm x-c\tau\bm e_1,t-\tau)
=-c\partial_{x_1}\bm S-\bm g$, integration by parts gives
\begin{equation}
\bm G^{\rm surf}(\bm x,t;c)=\bm G^{\rm surf}(\bm x,t;0)
-c\int_0^t\partial_{x_1}\bm G^{\rm surf}
(\bm x-c\tau\bm e_1,t-\tau;0)\dd\tau.
\label{eq:surface-volterra-main}
\end{equation}
away from source coincidence. This is an exact identity, not a small-speed
approximation.

\subsection{Buried-receiver Volterra integral and sign conventions}

The Volterra construction above is not restricted to a surface receiver. If
$\bm S^{J}(x_1,x_2,x_3,t)$ denotes the stationary Johnson step tensor for a
surface point force and a receiver at depth $x_3$, the independent causal
trajectory sum is
\begin{equation}
\bm G^{J}_{c}(\bm x,t)=\bm S^{J}(\bm x,t)
-\bm S^{J}(\bm x-ct\bm e_1,0^+)
-c\int_0^t\partial_{x_1}\bm S^{J}
(\bm x-c\tau\bm e_1,t-\tau)\dd\tau .
\label{eq:johnson-volterra-main}
\end{equation}
The usually vanishing $0^+$ endpoint is retained in the implementation so
that the stated source history is unambiguous. Equation
\eqref{eq:johnson-volterra-main} represents a unit step load that starts at
the origin at $t=0$; it must not be replaced by a windowed sum of stationary
step values or multiplied by an empirical factor of $c$.

Equation~\eqref{eq:johnson-volterra-main} must be interpreted
distributionally at a body-wave front.  For the $P$ front, put
$\bm y(\tau)=\bm x-c\tau\bm e_1$ and
$h_P(\tau)=t-\tau-|\bm y(\tau)|/C_P$.  Away from tangential Mach caustics
(where the arrival Jacobian vanishes), if $A_P$ is the jump of the
stationary $P$ step at $h_P=0$, then the measure-valued part omitted by a
pointwise centred spatial difference is summed over all simple causal roots
$\tau_j\in(0,t)$ with $-1+c y_1(\tau_j)/(C_P|\bm y(\tau_j)|)\ne 0$:
\begin{equation}
 \Delta G_c^{P}=c\sum_{\substack{h_P(\tau_j)=0 \\ \dot h_P(\tau_j)\ne 0}}
 \frac{y_1(\tau_j)A_P(\bm y(\tau_j))}
 {C_P|\bm y(\tau_j)|
  \left|-1+c y_1(\tau_j)/(C_P|\bm y(\tau_j)|)\right|}.
\label{eq:johnson-p-front-measure}
\end{equation}
This term is evaluated at the exact simple roots of the moving-arrival
quadratic (a double tangential root corresponds to a Mach-cone caustic, where
the response diverges integrably and is evaluated away from the caustic or
after finite-bandwidth filtering). Consequently, convergence under a smaller
spatial-difference width is not by itself sufficient: both widths can miss the
same narrow approximation to the Dirac measure.

The $S$ front requires the same measure construction with $C_P$ replaced by
$C_S$, but its stationary histories are individually logarithmically
singular. Their paired one-sided difference has a finite jump $A_S$; the
implementation evaluates this difference before extrapolating to the front.
For post-$S$ times, the regular Volterra part is split at every exact moving
$P$ and $S$ root and each panel is mapped by a squared-sine endpoint
transformation. Centred-difference samples that straddle a front are omitted,
and equations~\eqref{eq:johnson-p-front-measure} and its $S$ analogue are
then restored explicitly.

An inspection of the buried $P$ reduction highlights an essential distinction
between the Johnson angular variable $q_J$ used in $\eta$, $\zeta$, $\gamma$,
and $\mathcal R$ and the Cagniard variable entering the source-motion factor.
Direct substitution in \citet{BVK99} equation~(51) gives the exact map
\begin{equation}
p_D=-q_J,\qquad
W_P=(-c q_J-\sec\phi)^2+c^2p^2\tan^2\phi .
\label{eq:buried-p-motion-map}
\end{equation}
With this sign convention, the angular contours for all three receiver
components reproduce a direct evaluation of \citet{BVK99} equations~(48), (49),
and (51) over $c=(0.01,0.10,0.30)$ and nine time/component cases with maximum
absolute difference $5.34\times10^{-10}$. The contour, pole locations,
residues, and half-weight crossing rules are transformed consistently together,
with the \citet{BVK99} erratum normalization $1/(\mu c)$ applied to the central
$S$- and $P$-load residues (eqs.~40 and 58). At the subsonic $c=1$ crossing,
the contour and combined residue jumps cancel for all three receiver
components, leaving a maximum two-sided change of $3.83\times10^{-7}$; at
$c=0.1$, the uncancelled fraction is $2.26\times10^{-5}$. For supershear
speeds ($c>C_S$), the $S$-pole head detour (\citet{BVK99}, eq.~43) requires a
notation-sensitive distinction: in \citet{BVK99}'s notation, lower-case
$r_{\rm BVK}^2=x_1^2+x_2^2$ (our $R^2$) and upper-case
$R_{\rm BVK}^2=x_1^2+x_2^2+x_3^2$ (our $r^2$) are swapped relative to
Section~2. \citet{BVK99} equation~(42) contains the horizontal radius
$R^2=x_1^2+x_2^2$, whereas $T_{\rm sub}=r^2/(cx_1)$ contains the 3-D radius
$r^2=x_1^2+x_2^2+x_3^2$. With this distinction, the $[10,1,2]$ receiver has
non-empty head intervals of $1.797\times10^{-2}$ and $4.688\times10^{-3}$~s
for $c=6$ and $9$, respectively, evaluated on the causal lower $P$-branch lip
$\eta=-i|\eta|$. This complete dimensional contour-and-pole assembly forms the
reference vertical column, while the conditioned surface branch handles the
exact $x_3\to 0^+$ limit.

Returning to the exact surface-to-surface case ($x_3\to 0^+$), the remaining
numerical difficulty is the simple Rayleigh zero $\mathcal R=0$, which lies on
the literal real surface contour $p\in[0,p_{\max}]$ (and $[0,s_{\max}]$) once
$q_0=t/R>C_R^{-1}$, at $p_R=\sqrt{q_0^2-C_R^{-2}}$ (angular positions
$\xi_P=\arcsin(p_R/p_{\max})$ and $\xi_S=\arcsin(p_R/s_{\max})$). Unpartitioned
adaptive quadrature misses its residue or exhausts its interval limit. On the
exact causal lip $q=q_0+i0^+$, the vertical slownesses select
$\eta_f=-i\sqrt{q_0^2-p^2-C_f^{-2}}$ for $p<p_f$ and
$\sigma(p,q_0+i0^+)=\partial_p\sigma(p_R)(p-p_R)-i0^+$ with
$\partial_p\sigma(p_R)=-2p_R\,\dd\sigma/\dd(s^2)|_{s^2=C_R^{-2}}>0$.
Subtracting the simple-pole singular part $A_f/(\xi-\xi_f)$ from each
shared-node $P$ and $SV$ density leaves a smooth remainder integrated directly
on $[0,\pi/2]$ (evaluated numerically with causal-lip shift
$q_{\rm lip}=q_0+i\,10^{-13}\max(1,q_0)$, continuous linear interpolation of
the removable $0/0$ remainder within
$d=\min(10^{-4},0.25\min(\xi_f,\pi/2-\xi_f))$ of $\xi_f$, and adaptive
tolerances $\mathrm{RelTol}=10^{-8}$, $\mathrm{AbsTol}=10^{-10}$), while the
singular part evaluates in closed form by the Sokhotski--Plemelj identity as
$A_f[\ln((\pi/2-\xi_f)/\xi_f)+i\pi]$. Evaluating the horizontal and vertical
moving-source pole residues on the consistent $x_3\to 0^+$ causal lip
$q=\bar q+i0^+$ then provides a single unified exact-$x_3=0$ Cagniard--de Hoop
solver across all nine tensor slots across the subcritical and supercritical
speed regimes (away from the indicated singular cases), enforcing exact surface
antisymmetry $G_{3h}=-G_{h3}$. For the stationary $c=0$ endpoint and the
optional Kausel--Volterra cross-check (which locates the moving $P$, $S$, and
Rayleigh intersections from
\begin{equation}
 v^2(t-\tau)^2=(x_1-c\tau)^2+x_2^2,
\label{eq:moving-arrival-quadratic}
\end{equation}
and inserts symmetric local panels about every admissible root), the
post-Rayleigh mixed displacement $U_{rz}(T)$ for $T>T_R$ augments the bundled
third-party \texttt{Lamb\_3D.m} (v3.3) with the exact elliptic-integral
continuation $U_2(T)+U_4(T)$ (evaluated by 32-point Gauss--Legendre quadrature
in both the $c=0$ wrapper and the Kausel reference), which retains the
post-Rayleigh time dependence (including $T>2$) and tends to the Cerruti static
limit $(1-2\nu)/(4\pi\mu r)$ as $T\to\infty$.

At $x=[0.15,0.20,0]$~km and $t=(0.4,0.6,0.8,1.2)\,\mathrm{s}$, the $c=0$
Kausel-based surface wrapper reproduces the mixed stationary reference to
$3.61\times10^{-16}$ (and to $\le 4.44\times10^{-16}$ over the full 241-sample
grid of Fig.~\ref{fig:surface-kausel-limit}, plotted with an IEEE
double-precision floor $\epsilon\approx 2.22\times10^{-16}$ on the logarithmic
error axis, verifying index mapping, signs, and continuation consistency), the
antisymmetry residual is zero, and—as an independent finite-$c$ check—the
maximum difference of the direct exact-$x_3=0$ Cauchy-PV Cagniard--de Hoop
solver from stationary Kausel decreases linearly as $O(c)$ from
$1.10\times10^{-3}$ at $c=10^{-3}$ to $5.48\times10^{-4}$ at $c=5\times10^{-4}$
and $1.10\times10^{-4}$ at $c=10^{-4}$. Before the Rayleigh arrival, the direct
contour and Volterra forms agree to $6.78\times10^{-9}$. The complete surface
tensor therefore has both a consistent stationary limit and a single unified
exact-$x_3=0$ evaluation across subcritical and supercritical speeds away from
distributional wavefronts.

\section{Verification and benchmark results}

The validation logic used throughout the paper has three layers. First, the
transformed traction system and transformed source columns are exact analytic
statements. Secondly, the reduced-family implementation is verified against the
transformed derivation family by family, establishing roundoff-level internal
closure independently of any plotting choice. Thirdly, all nine tensor
components are checked at finite speeds across subsonic, transonic, and
supersonic regimes against two independent numerical routes: a full-plane
Laplace--Fourier inversion of the transformed columns (which independently
verifies the Cagniard--de Hoop contour deformation and quadrature) and a
completely independent frequency--wavenumber semi-analytic solver (SAM)
coupled with causal trajectory delay-and-sum integration.
Whenever moving results are compared against the stationary Johnson tensor, we
use the stationary orientation index $\mathrm{ori}=10m+j$ and apply a minus
sign when exactly one of the source or receiver indices equals $3$; this is
purely a convention bridge between the moving-source tensor indexing and the
external stationary bundle rather than an additional physical assumption.

\subsection{Stationary limits and internal closure}

The full $3\times3$ moving-source solver is first verified through its
stationary ($c\to0^+$) limits and internal transform-domain identities:
\begin{enumerate}
\item \emph{Transform-domain and reduced-family closure:} the transformed
source columns satisfy the traction boundary condition and bulk Navier
equations to roundoff ($1.67\times10^{-14}$) for all three force directions
$m=1,2,3$; each reduced wave family ($P,S_1,S_2,S\!-\!P,SH$) matches its
exact transform-domain reference, and the assembled time-domain totals close
to $1.74\times10^{-13}$ ($e_1\!\to\!u_1$ at $R_1$) and $2.56\times10^{-14}$
($e_2\!\to\!u_2$ at $R_3$).
\item \emph{Symmetry and linearity:} arbitrary vector-force superposition is
exact (max difference $0$ across 4 multi-speed cases) and $x_2$-mirror parity
$G(x_1,-x_2,x_3,t)=D G(x_1,x_2,x_3,t)D$ with $D=\mathrm{diag}(1,-1,1)$ is
exact across all nine vertical and horizontal slots at $c=0,1,6,9$ for both
buried and exact free-surface receivers (max difference $0$, including both
the buried vertical and surface horizontal supershear $S$-head detour windows),
further corroborated by independent buried negative-$x_2$ supersonic ($c=9$)
full-plane Laplace checks ($3.75\times10^{-7}$--$8.40\times10^{-4}$ relative
error; \texttt{full\_\allowbreak tensor\_\allowbreak mirror\_\allowbreak symmetry.txt}).
\item \emph{Buried and free-surface stationary limits:} in the $c\to0^+$
limit ($c=10^{-6}$), all sampled horizontal and vertical buried slots agree
with the stationary \citet{Johnson1974} tensor to $8.57\times10^{-10}$ total
($8.46\times10^{-10}$ familywise) using the mixed-index convention
$(-1)^{\delta_{m3}\oplus\delta_{j3}}$. On the free surface ($x=[0.15,0.20,0]$~km), evaluating the continuous
$x_3\to0^+$ limit avoids the singular branch discontinuity at $x_3=0$: the
historical contour-based stationary $G_{33}$ audit agrees with the
\citet{Kausel2013} Lamb step benchmark (preserving the constant post-Rayleigh
step tail) to a measured $6.1\times10^{-4}$ relative to peak over the
pre-endpoint window and $4.3\times10^{-6}$ in the late tail, while the
Kausel-based $c=0$ wrapper reproduces the mixed stationary reference to
$4.44\times10^{-16}$ (with $O(c)$ approach of the direct finite-$c$ Cauchy-PV
solver down to $1.10\times10^{-4}$ at $c=10^{-4}$).
In addition, an independent smooth-windowed vertical-curl test
(\texttt{surface\_\allowbreak api\_\allowbreak sh\_\allowbreak signed\_\allowbreak curl.txt};
$x_1=2,x_2=1$, $C_P=2,C_S=1,\mu=1$, smooth window
$\phi(t)=[1-((t-3)/1.5)^2]^3$ on $(1.5,4.5)$~s, centred difference step
$h=0.01$, zero non-finite evaluations)
verifies the production exact-surface ($x_3=0$) API
(\texttt{moving\_\allowbreak surface\_\allowbreak full\_\allowbreak unit\_\allowbreak source})
directly against the exact 3-D scalar $SH$ compliance oracle
$A_\phi(x_1,x_2,x_3)=\int_0^\infty\phi(\tau+r_\tau/C_S)/(2\pi\mu r_\tau)\,\dd\tau$
across $c/C_S\in\{0,0.7,1.3\}$, reporting the joint horizontal curl-vector
error $E_H=\|\bm m_H-\bm m_H^{\rm ref}\|_2/\|\bm m_H^{\rm ref}\|_2$ and
vertical-source zero-reference error $E_3=|m_3|/\|\bm m_H^{\rm ref}\|_2$
against the matched central-difference oracle ($h=0.01$; analytic-derivative
reference values are also archived in the text log, giving $E_H=0.194\%$,
$0.0034\%$, and $0.0051\%$): calling the unified Cauchy-PV exact-$x_3=0$ solver
directly matches $-\partial_{x_2}A_\phi$ ($m=1$) and $+\partial_{x_1}A_\phi$
($m=2$) with $E_H=0.194\%$ at $c/C_S=0$ ($E_3=6.25\times10^{-7}$),
$E_H=0.0030\%$ at sub-Rayleigh $c/C_S=0.7$ ($2.93\times10^{-5}$ on $m=1$,
$5.84\times10^{-5}$ on $m=2$, $E_3=5.19\times10^{-6}$), and $E_H=0.0017\%$ at
supershear/super-Rayleigh $c/C_S=1.3$ ($3.49\times10^{-4}$ on $m=1$,
$8.73\times10^{-6}$ on $m=2$, $E_3=1.66\times10^{-6}$,
$|m_3|=2.49\times10^{-7}$). The $c/C_S=1.3$ error reduction from $0.0068\%$
($h=0.02$) to $0.0017\%$ ($h=0.01$) is consistent with second-order spatial
differencing based on two step sizes, and the result is stable under outer
quadrature refinement ($n_{\mathrm{GL}}=16\to 32$: $E_H=0.0017\%$ in both
cases). Auxiliary shallow-buried Cagniard--de Hoop ($x_3=5\times10^{-3}$:
$E_H\le 0.021\%$, $|m_3|\le 2.33\times10^{-5}$; $x_3=2.5\times10^{-3}$:
$E_H\le 0.078\%$, $1.21\%$ worst $m_1$, $|m_3|\le 8.94\times10^{-4}$) and
independent weak-form Kausel--Volterra ($E_H=0.21$--$0.56\%$, $8.48\%$ on the
small $m_1$ slot at $c/C_S=1.3$, $|m_3|\le 5.16\times10^{-6}$) checks
(\texttt{surface\_\allowbreak sh\_\allowbreak signed\_\allowbreak curl.txt})
provide corroborating benchmarks across all three tested speeds (stationary,
sub-Rayleigh, and supershear/intersonic), with sensitivity to shallow-depth and
weak-form quadrature in the smaller components.
\item \emph{Buried finite-speed Volterra checks:} compared with the
independent front-regularized Johnson trajectory oracle in
equation~\eqref{eq:johnson-volterra-main}, the vertical solver agrees to
$3.74\times10^{-4}$ in the pre-$S$ $P$ window, $2.76\times10^{-4}$ in the
post-$S$ regime, and median errors of $6.60\times10^{-5}$ ($c=6$) and
$7.60\times10^{-5}$ ($c=9$) across transonic and supersonic traces.
\end{enumerate}

\subsection{Finite-speed full-plane Laplace--Fourier verification}

The transformed columns satisfy the traction boundary condition and the Navier
equations to roundoff. Their direction-dependent limit at
$(\alpha,\beta)=(0,0)$ is integrated using the symmetric-cell averages
$\langle\cos^2\vartheta\rangle=\langle\sin^2\vartheta\rangle=1/2$ and
$\langle\sin\vartheta\cos\vartheta\rangle=0$. The unit-force normalization is $1/(\mu c)$ \citep{BVK99Erratum}, where the
$1/c$ factor cancels the $c$ arising from $(i\alpha-c^{-1})^{-1}$ in the
half-range $SH$ reduction (Appendix~B). Note that this full-plane test uses the
same transformed source columns from Section~\ref{sec:transformed-columns}; it
therefore provides an independent numerical check of the Cagniard--de Hoop
contour deformation, pole residues, and time-domain quadrature, while
derivation-level independence is supplied by the Johnson, Kausel--Lamb, and
all-speed SAM benchmarks.

At $s=1$, the unfitted full-plane transform was evaluated at fixed
$\Delta k=0.025$ while the half-width $K$ of the square transform domain was
increased from 4 to 10, and compared against an arrival-split adaptive
numerical Laplace transform (\texttt{split\_integral}, splitting at the $P$,
$S$, $S\!-\!P$ head, and pole-crossing times up to $t_{\max}=25$~s). For
$e_1\!\to\!u_1$ at $R_1=[10,1,2]$ ($c=1$), the relative discrepancies at
$K=(4,6,8,10)$ are
$(7.13\times10^{-5},\,1.04\times10^{-6},\,1.74\times10^{-8},\,1.99\times10^{-8})$,
converging to a $\sim 2\times10^{-8}$ quadrature plateau;
for $e_2\!\to\!u_2$ at $R_3=[1,10,2]$ ($c=1$), they converge as
$(7.77\times10^{-4},\,3.18\times10^{-6},\,1.30\times10^{-6},\,9.44\times10^{-7})$.
Refining $\Delta k=(0.05,0.025,0.0125)$ at $K=8, s=1$ leaves the full-plane
integral unchanged to 11 significant digits (relative change
$1.11\times10^{-11}$ for $e_1\!\to\!u_1$ and $4.20\times10^{-11}$ for
$e_3\!\to\!u_3$; \texttt{fullplane\_\allowbreak s\_\allowbreak and\_\allowbreak dk\_\allowbreak scaling.txt}), confirming that
$\Delta k=0.025$ is fully converged. Testing multiple real Laplace parameters
$s\in\{0.5,1.0,2.0\}$ across 15 cases spanning subsonic ($c=1$), transonic
($c=6$), and supersonic ($c=9$) speeds with no amplitude fitting (scaling
$K=\max(8,8/s)$ and $t_{\max}=\max(18,22/s)$) confirms the exact
$1/(4\pi^2\mu c)$ moving-step Laplace normalization with zero extra power of
$s$: relative errors span $2.11\times10^{-6}$--$7.54\times10^{-3}$ across all
15 cases, including supersonic $c=9$ errors of $4.99\times10^{-6}$,
$2.11\times10^{-6}$, and $2.13\times10^{-6}$ ($e_1\!\to\!u_1$) and
$3.85\times10^{-5}$, $2.06\times10^{-5}$, and $7.92\times10^{-6}$
($e_2\!\to\!u_3$), subsonic $c=1$ errors of
$5.99\times10^{-6}$--$2.06\times10^{-5}$ ($e_1\!\to\!u_1$) and
$9.66\times10^{-5}$--$5.46\times10^{-4}$ ($e_3\!\to\!u_3$), and transonic
mixed-slot $c=6$ ($e_3\!\to\!u_1$) errors of $7.54\times10^{-3}$ ($s=0.5$),
$1.68\times10^{-3}$ ($s=1$), and $3.67\times10^{-4}$ ($s=2$).

To verify the complete $3\times3$ tensor across speed regimes and geometries,
a 45-case matrix was evaluated at $K=8$, $\Delta k=0.025$, $s=1$ for all nine
source--receiver slots ($e_1,e_2,e_3\to u_1,u_2,u_3$) at $R_1$ for $c=1,6,9$,
at $R_3$ for $c=1$, and at the behind-source receiver $R_{\rm neg}=[-10,1,2]$
for $c=1$ using faster 12-point arrival-split Gauss--Legendre quadrature
(\texttt{split\_gl}, whose fixed panel width sets a $\sim 2\times10^{-5}$
floor compared with adaptive \texttt{split\_integral}). Every case matches in
sign; the median relative error across all 45 cases is $2.67\times10^{-5}$,
including supersonic $c=9$ agreement to $1.65\times10^{-8}$ ($e_1\!\to\!u_1$),
$3.75\times10^{-7}$ ($e_2\!\to\!u_2$), and $3.05\times10^{-6}$
($e_3\!\to\!u_3$). Only one case has a relative error above $2.3\%$: the
near-zero cancellation entry $e_3\!\to\!u_1$ at $R_3$ (value
$-1.22\times10^{-9}$, absolute difference $9.05\times10^{-10}$, corresponding
to $1.2\times10^{-5}$ relative to the tensor norm). By dimensional analysis, a homogeneous elastic half-space response at fixed
wave-speed ratio $C_P/C_S$ (equivalently fixed Poisson's ratio $\nu$) depends
on load speed only through $M_S=c/C_S$ (with $M_P=M_S C_S/C_P$ fixed
simultaneously), dimensionless receiver coordinates $\bm x/L$, and
dimensionless time $C_S t/L$, with displacement scaling as $1/(\mu L)$. Thus
these canonical Poisson-solid crustal benchmark cases
($C_P=8$~km~s$^{-1}$, $C_S=4.62$~km~s$^{-1}$, $\nu\approx 0.25$;
$M_S\approx 0.22$, $1.30$, and $1.95$; $M_P\approx 0.13$, $0.75$, and $1.13$)
transfer directly to soft-soil moving loads having the same Poisson's ratio
and scaled geometry/time (e.g., $c\approx 22$--$195\,\mathrm{m\,s^{-1}}$ for
$C_S=100\,\mathrm{m\,s^{-1}}$ at $\nu=0.25$), whereas higher-$\nu$ soft clays
shift $M_P$ downward at the same $M_S$ and are examined directly in
Section~\ref{sec:softsoil-parametric}.

Table~\ref{tab:validation-summary} summarizes the complete internal closure
and external verification hierarchy across all nine tensor slots and Mach
regimes.

\begin{table}[htbp]
\centering
\caption{Condensed validation summary for the moving-source surface-force Green
tensor, separating internal analytic/closure checks from external verification
across all nine source--receiver slots, subsonic/transonic/supersonic speeds
($c=0,1,6,9$), and ahead/behind-source geometries (LP denotes $0.04$-s Gaussian
low-pass filtering).}
\label{tab:validation-summary}
\scriptsize
\setlength{\tabcolsep}{3pt}
\begin{tabular}{>{\raggedright\arraybackslash}p{0.22\textwidth}>{\raggedright\arraybackslash}p{0.34\textwidth}>{\raggedright\arraybackslash}p{0.38\textwidth}}
\toprule
Check layer & Scope (slots, geometry, speed) & Result \\
\midrule
Internal: traction \& compliance & $e_1,e_2,e_3\to u_1,u_2,u_3$ (9 slots, 3 wavenumbers) & max residual $1.67\times10^{-14}$; surface $\bm H$ diff $6.13\times10^{-15}$ \\
External: Johnson stationary & $e_1,e_2\to u_1,u_2,u_3$, $R_1,R_3$, $c=10^{-6}$ (48 cases) & max total diff $8.57\times10^{-10}$; max family diff $8.46\times10^{-10}$ \\
Internal: linearity & $e_1,e_2,e_3$ combinations, $R_1,R_3$, $c=1,6,9$ (4 cases) & max diff $0$ (exact) \\
Internal/FP: mirror parity & all 9 slots, buried \& surface, $c=0,1,6,9$ & wrapper parity $0$; buried ($x_3=2$, $x_2<0,c=9$) FP $3.75\times10^{-7}$--$8.40\times10^{-4}$ \\
Internal: reduced-total & $e_1\!\to\!u_1$ ($R_1$) and $e_2\!\to\!u_2$ ($R_3$) & max time diff $1.74\times10^{-13}$ / $2.56\times10^{-14}$ \\
External: surface Kausel & $c\to0^+$ mixed block \& $G_{33}$, $x=[0.15,0.20,0]$ & $c=0$ wrapper $4.44\times10^{-16}$, direct CdH-PV $O(c)$ to $1.10\times10^{-4}$; $G_{33}$ $6.1\times10^{-4}$ ($4.3\times10^{-6}$ tail) \\
External: $SH$ signed curl & exact 3-D $SH$ oracle, $c/C_S=0,0.7,1.3$ ($x_3=0,5\times10^{-3},2.5\times10^{-3}$) & prod.\ $x_3=0$ API (matched FD $h=0.01$): $E_H=0.194\%,0.0030\%,0.0017\%$ ($E_3\le 5.19\times10^{-6}$, $0$ non-finite); shallow CdH $E_H\le 0.078\%$; weak $E_H\le 0.56\%$ \\
Full-plane: box, $s$, $\Delta k$ & 15 multi-$s$ cases ($s=0.5,1,2$, $c=1,6,9$) \& $K/\Delta k$ scans & $2\times10^{-8}$ ($R_1$), 11-digit $\Delta k$; multi-$s$ $2.11\times10^{-6}$--$7.54\times10^{-3}$ \\
Full-plane: 9-slot matrix & all 9 slots, $R_1$ ($c=1,6,9$), $R_3,R_{\rm neg}$ ($c=1$, 45 cases) & median rel err $2.67\times10^{-5}$ ($1.65\times10^{-8}$ for $e_1\!\to\!u_1, c=9$) \\
External: SAM (subsonic) & all 9 slots, buried $x=[1.0,0.5,0.15]$, $M_S=0.25$ & $r\ge 0.9971$ raw ($0.99992$ LP); $L_2$: $0.12$--$1.35\%$ LP \\
External: SAM (trans./super.) & all 9 slots, buried $x=[1.0,0.5,0.15]$, $M_S=1.2, 2.2$ ($Q_S=10^6$) & $r\ge 0.99935$ ($M_S=1.2$), $r\ge 0.99906$ ($M_S=2.2$); $L_2$: $0.56$--$4.72\%$ LP \\
\bottomrule
\end{tabular}
\end{table}

\subsection{Representative benchmark figures}

\begin{figure}[htbp]
\centering
\includegraphics[width=\textwidth]{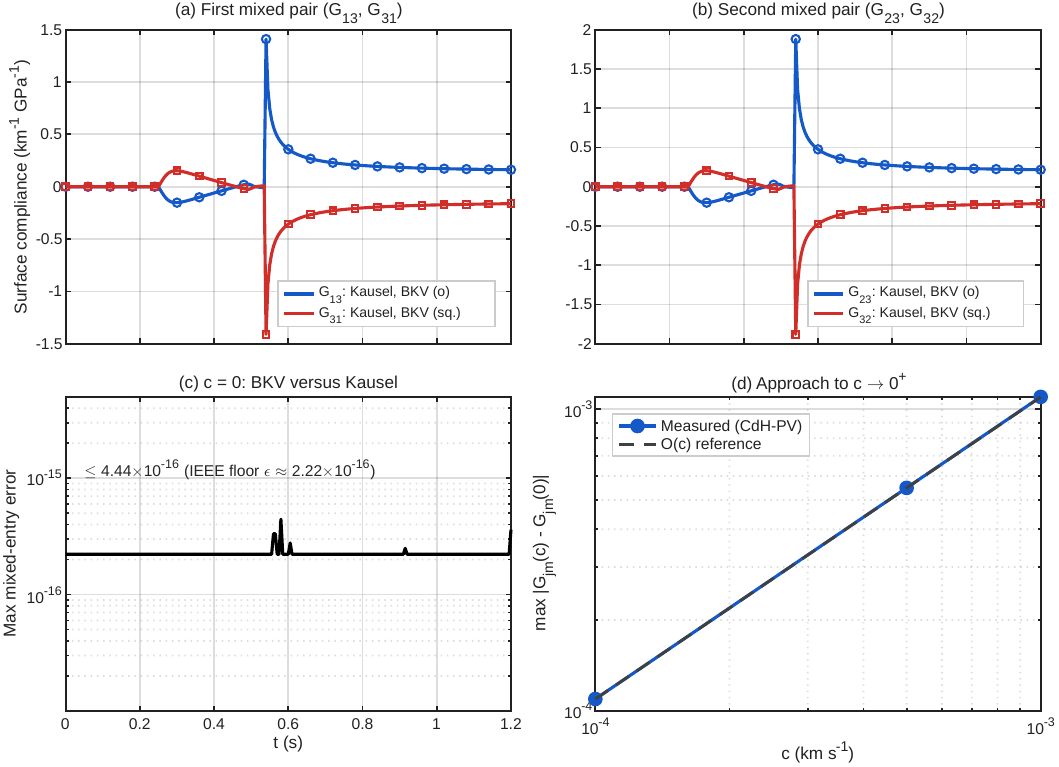}
\caption{Surface-to-surface stationary-limit validation at
$x=[0.15,0.20,0]$~km ($C_P=1$~km~s$^{-1}$, $C_S=0.5$~km~s$^{-1}$,
$\rho=1.8$~g~cm$^{-3}$; compliance in $\mathrm{km^{-1}\,GPa^{-1}}$).
Top: the four mixed components; \citet{Kausel2013} histories are solid and
values returned through the BVK surface interface are markers, verifying
$G^{\rm surf}_{3h}=-G^{\rm surf}_{h3}$. Bottom left: maximum pointwise
$c=0$ discrepancy ($\le 4.44\times 10^{-16}$, plotted with an IEEE floor
$\epsilon\approx 2.22\times 10^{-16}$). Bottom right: maximum finite-$c$
difference of the exact-$x_3=0$ Cauchy-PV solver from stationary Kausel at
$t=(0.4,0.6,0.8,1.2)$~s ($1.10\times10^{-4}$, $5.48\times10^{-4}$, and
$1.10\times10^{-3}$ at $c=10^{-4}$, $5\times10^{-4}$, and
$10^{-3}$~km~s$^{-1}$), following the $O(c)$ reference.}
\label{fig:surface-kausel-limit}
\end{figure}

Figure~\ref{fig:surface-kausel-limit} gives the surface-limit mapping and
conditioning check for all four mixed entries. Solid curves are the
Kausel--Lamb tensor and markers are values returned through the conditioned
BVK surface interface, thereby checking the Cartesian mapping, tensor
indices, and signs. The convergence panel uses the four-time suite on both
sides of the $S$ and Rayleigh arrivals, not a fitted asymptotic coefficient.
As an independent pre-Rayleigh check, the original BVK contour and Volterra
representations differ by only $6.78\times10^{-9}$.

\begin{figure}[htbp]
\centering
\includegraphics[width=\textwidth]{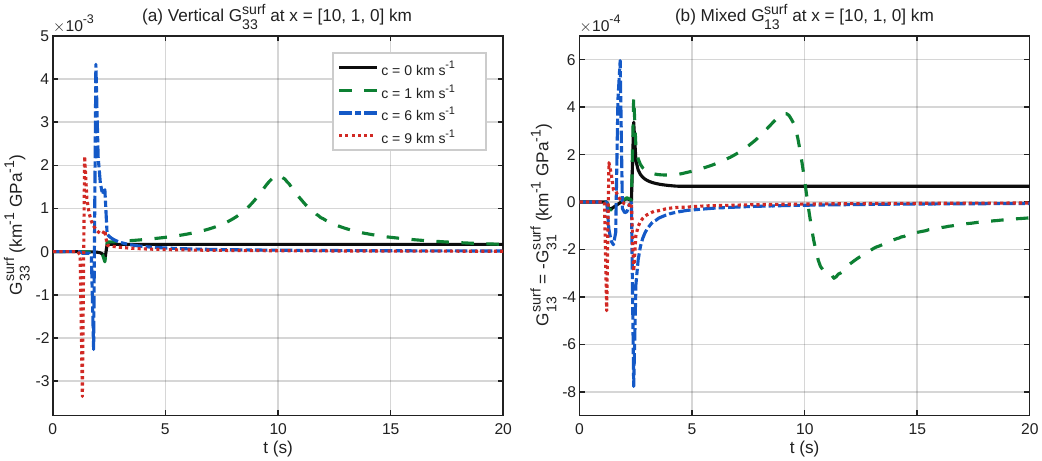}
\caption{Free-surface four-speed response (in $\mathrm{km^{-1}\,GPa^{-1}}$) at
$x=[10,1,0]$~km for $c=0,1,6,9$~km~s$^{-1}$ ($C_P=8$~km~s$^{-1}$,
$C_S=8/1.732\approx 4.62$~km~s$^{-1}$, $\rho=3.3$~g~cm$^{-3}$; $c=0$ is the
stationary \citet{Kausel2013} reference): (a)~vertical response
$G_{33}^{\rm surf}$ and (b)~mixed horizontal--vertical response
$G_{13}^{\rm surf}=-G_{31}^{\rm surf}$. The subsonic traces have broad passage
arrivals, whereas the transonic and supersonic cases concentrate energy into
sharp moving wavefronts.}
\label{fig:surface-four-speed}
\end{figure}

Figure~\ref{fig:surface-four-speed} is an archived Volterra illustration of the
exact-surface counterpart of the buried-receiver vertical benchmark, showing
both the vertical slot $G_{33}^{\rm surf}$ and the mixed horizontal--vertical
slot $G_{13}^{\rm surf}$ ($=-G_{31}^{\rm surf}$). It keeps the same material,
four speeds, and 0--20~s window, changing only the receiver from
$R_1=[10,1,2]$ to $R_1^{\rm surf}=[10,1,0]$~km. Both panels were generated with
the optional Volterra representation~\eqref{eq:surface-volterra-main} using
2001 global time nodes, 2400 local arrival-panel nodes, and a centred spatial
step of $1.005\times10^{-2}$~km (halving that step in a representative $c=1$,
$t=8$--12~s refinement changes $G_{33}^{\rm surf}$ by at most
$4.34\times10^{-5}$). As an explicit non-$SH$ signed-amplitude regression of
the new unified exact-$x_3=0$ Cauchy-PV default on this same geometry
(\texttt{outputs/surface\_\allowbreak nonsh\_\allowbreak amplitude\_\allowbreak check.txt};
13 away-from-front, high-amplitude samples across $c=1,6,9$), the default API
agrees with the independent shallow-buried ($x_3=10^{-4}$~km) Cagniard--de Hoop
solver to $1.0\times10^{-7}$--$2.5\times10^{-5}$ relative difference on
$G_{33}^{\rm surf}$ and $3.6\times10^{-6}$--$2.8\times10^{-3}$ on
$G_{13}^{\rm surf}$ (matching the archived Fig.~\ref{fig:surface-four-speed}
Volterra $G_{33}^{\rm surf}$ to $5.7\times10^{-6}$--$8.2\times10^{-3}$, whereas
the earlier Volterra $G_{13}^{\rm surf}$ illustration exhibits post-Rayleigh
finite-difference and $T>2$ clamping bias and is therefore retained strictly as
a qualitative Volterra waveform illustration rather than a quantitative peak
benchmark of the unified Cauchy-PV solver). Unlike the predominantly
unipolar vertical passage pulse in panel~(a), the mixed surface component
$G_{13}^{\rm surf}$ in panel~(b) exhibits a bipolar sign reversal across source
passage whose peak amplitude increases from $3.36\times10^{-4}$ ($c=0$) and
$4.41\times10^{-4}$ ($c=1$) to $7.77\times10^{-4}$ ($c=6$, transonic) and
$4.58\times10^{-4}\,\mathrm{km^{-1}\,GPa^{-1}}$ ($c=9$, supersonic), while
preserving exact antisymmetry $G_{31}^{\rm surf}=-G_{13}^{\rm surf}$ at every
speed. The distinct feature near $t=10$~s for $c=1$~km~s$^{-1}$ marks closest
source passage at $t_{\rm pass}=x_1/c=10$~s, well separated from the early
start-up $P$, $S$, and Rayleigh arrivals ($t\approx1.25$--$2.4$~s), where
$G_{33}^{\rm surf}$ peaks and $G_{13}^{\rm surf}$ crosses zero as the
horizontal pull reverses sign. By contrast, at $c=6$ and $9$~km~s$^{-1}$
closest passage occurs early ($t_{\rm pass}=1.67$ and $1.11$~s) alongside the
body and Mach wavefronts before the receding load decays toward zero well
before $5$~s, whereas the stationary $c=0$ curves settle onto constant
Boussinesq--Cerruti static offsets.

\begin{figure}[htbp]
\centering
\includegraphics[width=0.92\textwidth]{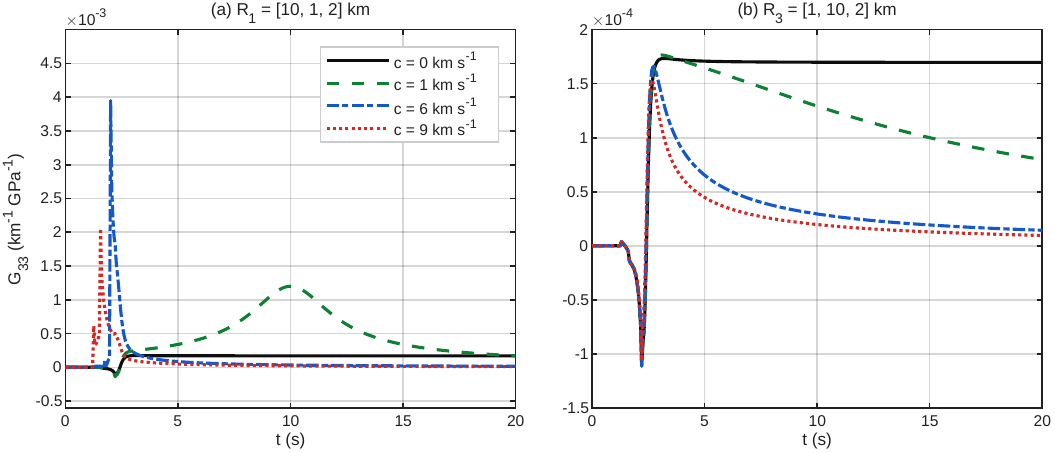}
\caption{Reproduction of the standard buried moving-load vertical benchmark
$G_{33}$ (in $\mathrm{km^{-1}\,GPa^{-1}}$) at $R_1=[10,1,2]$~km and
$R_3=[1,10,2]$~km for $c=0,1,6,9$~km~s$^{-1}$ ($C_P=8$~km~s$^{-1}$,
$C_S=8/1.732\approx 4.62$~km~s$^{-1}$, $\rho=3.3$~g~cm$^{-3}$; $c=0$ is the
stationary \citet{Johnson1974} reference), recomputed with the dimensional
BVK99 equations (24), (29), (40), (43), (51), and (58). Exact-$T_{\rm sub}$
samples use a symmetric two-sided contour--pole limit, while the physical
Mach peaks are retained. Independent Johnson-trajectory Volterra matrices
validate the plotted traces to a maximum relative error of
$4.20\times10^{-3}$ across all early/late control points (median errors
$6.60\times10^{-5}$ at $c=6$ and $7.60\times10^{-5}$ at $c=9$).}
\label{fig:vertical-figure7}
\end{figure}

Figure~\ref{fig:vertical-figure7} shows the recomputed vertical-force
benchmark at the two standard buried receiver geometries using the dimensional
contour--pole assembly, including the corrected $c=6$ and $c=9$ head detours.

At $x=[10,1,1]$, evaluating the explicit source-pole Cagniard residue (\citet{BVK99},
eqs.~40 and 58) for the transformed $P$, $SV$, and $SH$ source columns at
$i\alpha=1/c$ and $i\beta=\bar q+\bar q_0$ yields smooth speed continuity
across $c=1$: the $e_1\to u_1$ passage peaks at $c=0.95,1.00,1.05$ are
$6.615\times10^{-4}$, $6.619\times10^{-4}$, and $6.627\times10^{-4}$, with a
maximum one-sided crossing gap of $4.80\times10^{-7}$ over a $2\times10^{-3}$~s
separation across the full two-source, three-component suite.

\begin{figure}[htbp]
\centering
\includegraphics[width=\textwidth]{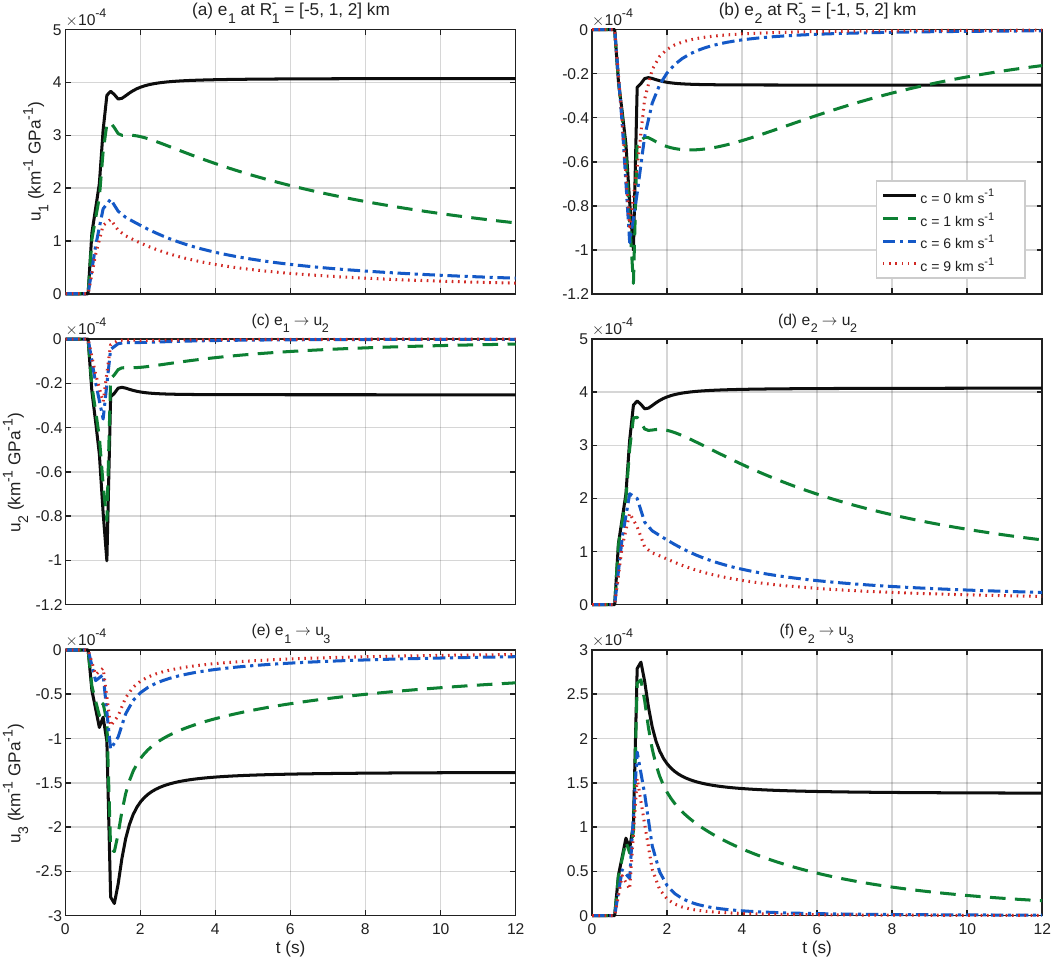}
\caption{Four-speed horizontal-force comparison (displacements $G_{jm}$ in
$\mathrm{km^{-1}\,GPa^{-1}}$) in the same two-receiver layout as
Figure~\ref{fig:vertical-figure7}. Left column, panels (a,c,e):
$e_1\rightarrow u_1,u_2,u_3$ at $R_1^-=[-5,1,2]$~km; right column, panels
(b,d,f): $e_2\rightarrow u_1,u_2,u_3$ at $R_3^-=[-1,5,2]$~km, both evaluated
directly for $+x_1$ motion at $c=0,1,6,9$~km~s$^{-1}$ ($C_P=8$~km~s$^{-1}$,
$C_S=8/1.732$~km~s$^{-1}$, $\rho=3.3$~g~cm$^{-3}$; $c=0$ is the stationary
\citet{Johnson1974} reference; the $c=1$ tail decays gradually beyond $t=12$~s
toward $20$~s). Because finite source speed breaks $x_1\leftrightarrow x_2$
rotational symmetry, the right column is computed directly rather than by
rotating the left column. Both receivers lie behind the source origin
($x_1<0$), so no source-pole crossing occurs for $t\geq0$.}
\label{fig:horizontal-four-speed}
\end{figure}

Taken together, Figures~\ref{fig:vertical-figure7}
and \ref{fig:horizontal-four-speed} show that the moving-load response does
not vary with speed through a simple amplitude scaling. The vertical column is
comparatively stable in shape and therefore remains a convenient reference
anchor, whereas the horizontal columns exhibit stronger component
redistribution and modal cancellation.

\FloatBarrier
\subsection{Cross-code time-domain benchmark against SAM}
\label{sec:sam-benchmark}

One intended use of the present tensor is as a calibration benchmark for
wavenumber-integration moving-source codes. Four practical rules apply:
\begin{enumerate}
\item match the source-time convention first (the present $G_{jm}$ is the
displacement generated by a moving \emph{unit-step} force; its fixed-receiver
time derivative $\partial_t G_{jm}$ is particle velocity, whereas arbitrary
force histories are assembled by causal trajectory superposition of stationary
impulse responses $g^0_{jm}$),
\item match tensor indexing and vertical-axis sign convention (source
direction $m$ versus receiver component $j$, with $x_3$ positive downward),
\item verify against the archived benchmark traces and stated filter
bandwidths, and
\item align conventions on the vertical column before checking the horizontal
columns.
\end{enumerate}

To verify all nine tensor components against a completely independent
derivation and code across all three Mach regimes, we benchmarked the
frequency--wavenumber semi-analytic method (SAM / \texttt{planeFK})
\citep[][whose standalone Fortran source is bundled under \texttt{sam/src/} in
the reproducibility archive]{HuZhuYao2026} coupled with a causal midpoint
trajectory delay-and-sum driver (\texttt{sam\_moving}) against the direct
Cagniard--de Hoop BVK solver. In \texttt{planeFK}, stationary elastodynamic
Green functions for a layered or homogeneous half-space are computed by
discrete-wavenumber integration with complex-frequency damping and inverse
fast Fourier transform (FFT), using $\Delta t=0.04$~s (Nyquist frequency
$12.5$~Hz) with $4\times$ zero-padded FFT interpolation to output sampling
$\Delta\tau=0.01$~s. Throughout this benchmark, waveform correlation $r$
denotes the uncentered normalized dot product (cosine similarity)
$a^\top b/(\|a\|_2\|b\|_2)$, $\mathrm{scale}=a^\top b/\|b\|_2^2$ is reported
purely as an amplitude diagnostic, and relative $L_2$ misfit is computed on
the unscaled waveforms without any amplitude fitting. In the BVK problem, a surface force moves along $+x_1$
at $\bm{x}_s^{\rm BVK}(\tau)=(c\tau,0,0)$ and is recorded at a buried
receiver $\bm{x}_r^{\rm BVK}=(x_1,x_2,z_0)$, with horizontal offset
$\Delta\bm{x}_h^{\rm BVK}(\tau)=(x_1-c\tau,\,x_2)$. Swapping source and
receiver by stationary Betti reciprocity,
$g_{jm}^{\rm stat}(\bm{x}_r,\bm{x}_s)=g_{mj}^{\rm stat}(\bm{x}_s,\bm{x}_r)$,
reverses the horizontal offset to $-\Delta\bm{x}_h^{\rm BVK}(\tau)$.
Applying a $180^\circ$ rotation about the vertical $x_3$-axis (which leaves a
horizontally isotropic half-space invariant) restores the positive horizontal
offset $+(x_1-c\tau,\,x_2)$, and by horizontal translation invariance of the
half-space this rotated configuration is equivalent to a buried source moving
along $+x_1$ at $(c\tau,0,z_0)$ recorded at a fixed surface receiver
$(x_1,x_2,0)$---i.e.\ the exact geometry evaluated by \texttt{sam\_moving}---while
flipping the sign of every horizontal vector component ($1,2$) and preserving
the vertical component ($3$). Because \texttt{planeFK} outputs the stationary unit-impulse displacement
Green function $g^0_{mj}$, causal trajectory summation
$\sum g^0_{mj}\Delta\tau$ in \texttt{sam\_moving} directly yields the moving
unit-step displacement tensor $G^{\rm SAM}_{mj}$ (despite legacy
\texttt{velocity\_*} column headers in the raw text files). Integrating
causally over $\tau\in[0,t]$ yields the exact unscaled mapping
\begin{equation}
G^{\rm BVK}_{jm}(x_1,x_2,z_0;c)
= (-1)^{\delta_{m3}\oplus\delta_{j3}}\,
G^{\rm SAM}_{mj}(x_1,x_2,z_s=z_0;c),
\label{eq:sam-reciprocity}
\end{equation}
for all nine slots without any amplitude fitting.

\begin{figure}[htbp]
\centering
\includegraphics[width=\textwidth]{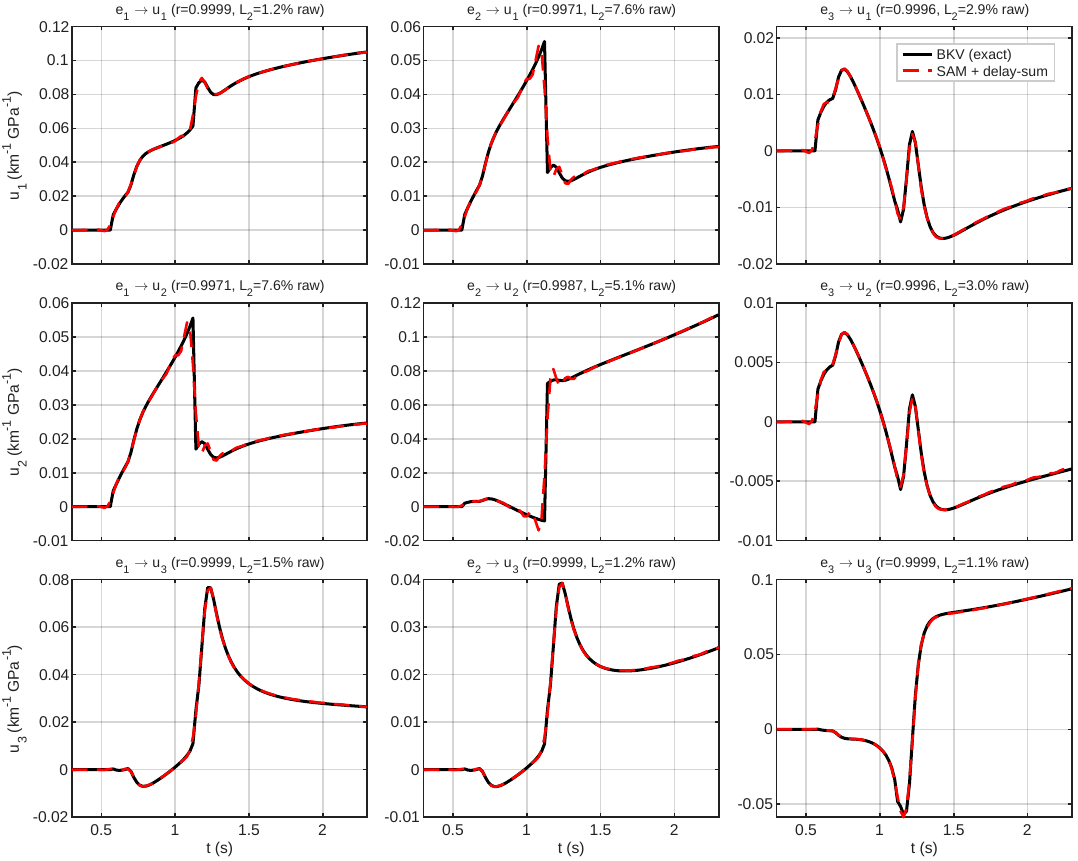}
\caption{Nine-slot time-domain cross-code benchmark (displacements $G_{jm}$ in
$\mathrm{km^{-1}\,GPa^{-1}}$) comparing the direct Cagniard--de Hoop BVK
Green tensor (solid black, $z_s=0$, $z_r=0.15$~km) against the independent
frequency--wavenumber SAM solver with causal delay-and-sum \citep[dashed red,
$z_s=0.15$~km, $z_r=0$, mapped via eq.~\eqref{eq:sam-reciprocity};][]{HuZhuYao2026}
at $x=[1.0,0.5,0.15]$~km, $c=0.25$~km~s$^{-1}$ ($M_S=0.25$),
$C_P=2.0$~km~s$^{-1}$, $C_S=1.0$~km~s$^{-1}$, and $\rho=1.8$~g~cm$^{-3}$.
Unfiltered waveforms are plotted with raw zero-lag correlation $r$ and
relative $L_2$ misfit over $t\in[0.3,2.3]$~s; under matched $0.04$-s Gaussian
low-pass filtering ($-3$~dB at $\approx 3.3$~Hz), all nine slots achieve
$r\ge 0.99992$ and $L_2=0.12\text{--}1.35\%$.}
\label{fig:sam-vs-bvk-benchmark}
\end{figure}

Three speed regimes were tested in the homogeneous half-space
($C_P=2.0$~km~s$^{-1}$, $C_S=1.0$~km~s$^{-1}$, $\rho=1.8$~g~cm$^{-3}$) at
$x=[1.0,0.5,0.15]$~km over $t\in[0.3,2.3]$~s:
\begin{itemize}
\item \emph{Subsonic ($c=0.25$~km~s$^{-1}$, $M_S=0.25$, $Q_S=10^4$, $Q_P=2\times10^4$):}
as shown in Figure~\ref{fig:sam-vs-bvk-benchmark}, the raw (unfiltered)
waveforms match with $0.9971\le r\le 0.99994$, amplitude scale
$0.9908\text{--}1.0013$, and relative $L_2$ misfit $1.08\text{--}7.60\%$
(dominated by SAM's $12.5$~Hz Nyquist smoothing of the sharp $S$ onset).
Under a matched $0.04$-s Gaussian low-pass filter ($-3$~dB cutoff
$\approx 3.3$~Hz), all nine slots agree with $r\ge 0.99992$, scale
$0.9945\text{--}1.0018$, and relative $L_2$ misfit $0.12\text{--}1.35\%$
($0.12\%$ for $e_1\!\to\!u_1$, $0.47\%$ for $e_2\!\to\!u_2$, $0.40\%$ for
$e_3\!\to\!u_3$).
\item \emph{Transonic ($c=1.2$~km~s$^{-1}$, $M_S=1.2$, $M_P=0.60$, $Q_S=10^6$, $Q_P=2\times10^6$):}
using a fine delay step $\Delta\tau_{\rm src}=0.005$~s in \texttt{sam\_moving}
and fine-sampled BVK ($\Delta t=0.0025$~s) prior to matched $0.04$-s Gaussian
low-pass filtering so the integrable $S$ Mach-cone singularity is accurately
integrated, all nine slots agree with $0.99935\le r\le 0.99998$, scale
$0.968\text{--}1.004$, and relative $L_2$ misfit $0.56\text{--}4.17\%$
($2.01\%$ for $e_1\!\to\!u_1$, $3.83\%$ for $e_2\!\to\!u_2$, $3.23\%$ for
$e_3\!\to\!u_3$, $0.56\%$ for $e_2\!\to\!u_3$).
\item \emph{Supersonic ($c=2.2$~km~s$^{-1}$, $M_S=2.2$, $M_P=1.10$, $Q_S=10^6$, $Q_P=2\times10^6$):}
under the same matched $0.04$-s low-pass comparison, all nine slots agree with
$0.99906\le r\le 0.99999$, scale $0.967\text{--}1.009$, and relative $L_2$
misfit $1.02\text{--}4.72\%$ ($4.72\%$ for $e_1\!\to\!u_1$, $1.64\%$ for
$e_2\!\to\!u_2$, $4.04\%$ for $e_3\!\to\!u_3$, $1.02\%$ for $e_2\!\to\!u_3$).
\end{itemize}
Across the transonic and supersonic nine-slot suites, the measured $0.04$-s
low-pass $L_2$ residuals ($0.56\text{--}4.72\%$ versus $0.12\text{--}1.35\%$
subsonic) reflect the steeper Mach-front gradients in the finite-bandwidth
comparison. Two targeted verification archives document key error sources on
representative traces. First, a three-way physical-quantity check on the
subsonic Fig.~\ref{fig:sam-vs-bvk-benchmark} $G_{33}$ trace
(\texttt{sam\_\allowbreak quantity\_\allowbreak verification.txt}) confirms that raw SAM output matches
BVK unit-step displacement $G_{33}$ ($r=0.99999$, $\mathrm{scale}=0.9993$,
$L_2=0.39\%$ under $0.04$-s low-pass filtering; and $0.039\%$ relative
difference on the near-stationary $c=0.01$~km~s$^{-1}$ late-time plateau),
whereas comparing raw SAM against BVK particle velocity $\partial_t G_{33}$
($L_2=99.15\%$) or $\int\mathrm{SAM}\,dt$ against BVK displacement
($L_2=65.14\%$) fails completely. Second, a single-parameter convergence scan on
the worst supersonic slot ($M_S=2.2$, $e_1\!\to\!u_1$;
\texttt{sam\_\allowbreak highspeed\_\allowbreak convergence.txt}) shows that refining BVK's pre-filter
sampling from $\Delta t=0.0025$~s to $0.00125$~s lowers the $0.04$-s low-pass
$L_2$ residual on that channel from $4.72\%$ to $1.56\%$ ($r=0.999918$,
$\mathrm{scale}=1.00872$) at $12.5$~Hz Nyquist and $1.51\%$ ($r=0.999926$) at
$25$~Hz Nyquist, with negligible sensitivity across
$\Delta\tau_{\rm src}\in\{0.01,0.005,0.0025\}$~s and
$Q_S\in\{10^4,10^5,10^6\}$. This demonstrates that pre-filter sampling across
the integrable Mach-cone singularity is the dominant residual source in the
tested $e_1\!\to\!u_1$ case, while the remaining channel residuals across the
18 transonic/supersonic slots are reported as measured. These buried-receiver
nine-slot benchmarks (archived in \texttt{sam\_vs\_bvk\_highspeed\_summary.txt})
provide independent cross-code verification across subsonic, transonic, and
supersonic regimes, while free-surface verification covers the stationary
limit and representative moving $G_{33}$ and $G_{13}$ cases.

\FloatBarrier

\section{Parametric insights and buried-receiver applications}

The main conceptual outcome of this work is that the full moving
surface-force Green tensor is structurally accessible from the transformed
traction system, whereas the vertical-load literature hides the key extension
because the $SH$ family vanishes for $m=3$. Once the general horizontal source
columns are derived, the reduction proceeds in the same Johnson contour
variables as the vertical reference solver, while all nine tensor components
are verified by both the 45-case full-plane Laplace--Fourier matrix (median
relative error $2.67\times10^{-5}$) and the all-speed 9-slot time-domain SAM
delay-and-sum benchmark ($r\ge 0.9990$, relative $L_2$ misfit
$0.12\text{--}4.72\%$ across subsonic, transonic, and supersonic regimes under
matched $0.04$-s low-pass filtering).

\subsection{Soft-soil Poisson's ratio and critical-velocity sensitivity}
\label{sec:softsoil-parametric}

\begin{figure}[htbp]
\centering
\includegraphics[width=\textwidth]{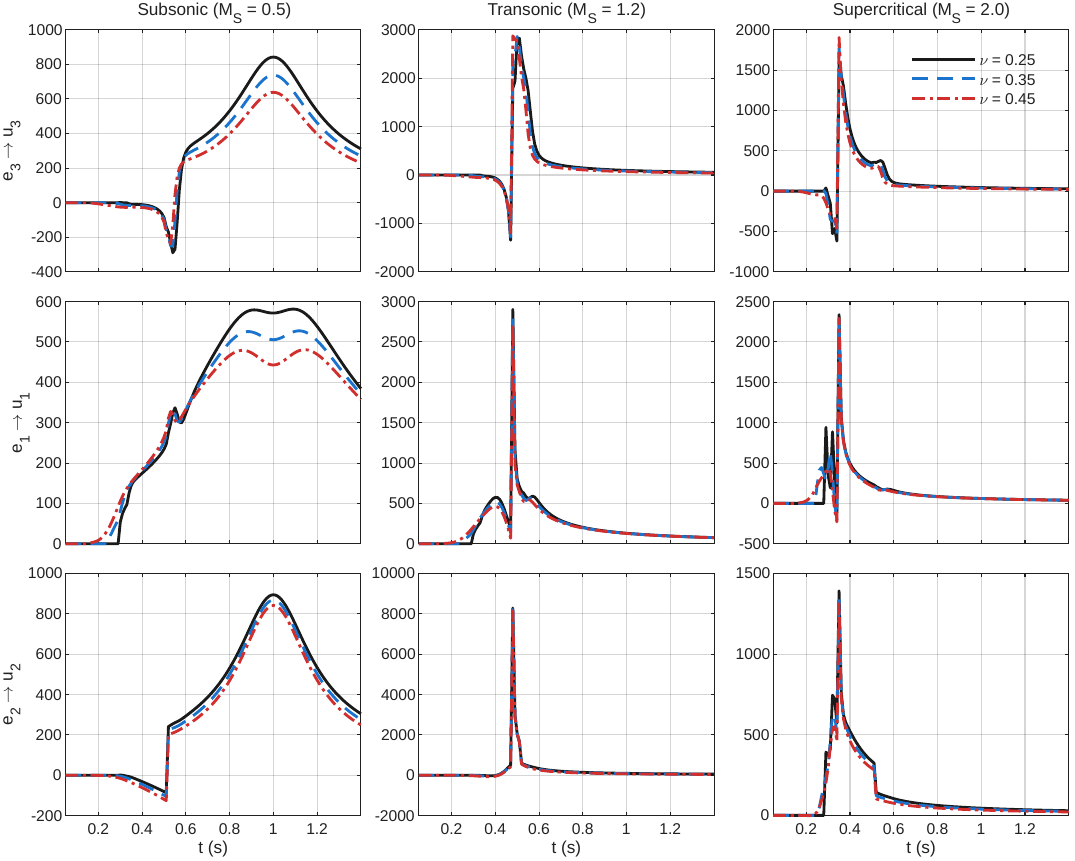}
\caption{Soft-soil parametric sensitivity of the moving-source Green tensor
$G_{jm}$ (in $\mathrm{km^{-1}\,GPa^{-1}}$) to Poisson's ratio $\nu=0.25$
(solid black, $C_P=173.2$~m~s$^{-1}$), $\nu=0.35$ (dashed blue,
$C_P=208.2$~m~s$^{-1}$), and $\nu=0.45$ (dash-dot red,
$C_P=331.7$~m~s$^{-1}$) at fixed $C_S=100$~m~s$^{-1}$,
$\rho=1.8$~g~cm$^{-3}$, and shallow roadside receiver $x=[50,10,5]$~m
(uniform $\Delta t=0.01$~s over $t\in[0.05,1.40]$~s). Rows show
$e_3\!\to\!u_3$, $e_1\!\to\!u_1$, and $e_2\!\to\!u_2$; columns show subsonic
($M_S=0.5$), transonic ($M_S=1.2$), and supercritical ($M_S=2.0$) load speeds.}
\label{fig:softsoil-poisson-mach}
\end{figure}

To illustrate the soil-dynamics behavior captured by the full $3\times3$
moving-source tensor, we perform a parametric study across soft-soil Poisson's
ratios $\nu\in\{0.25,0.35,0.45\}$ at fixed shear-wave speed
$C_S=100$~m~s$^{-1}$ ($0.10$~km~s$^{-1}$) and density
$\rho=1.8$~g~cm$^{-3}$ ($\mu=0.018$~GPa). As $\nu$ increases from dry sand or
stiff soil ($\nu=0.25$) to moist clay ($\nu=0.35$) and near-saturated soft
clay ($\nu=0.45$), the compressional speed increases from $C_P=173.2$ to
$208.2$ and $331.7$~m~s$^{-1}$ while the Rayleigh-to-shear speed ratio rises
from $C_R/C_S=0.919$ to $0.949$ \citep[cf.][]{HuJiang2024}.
Figure~\ref{fig:softsoil-poisson-mach} compares the vertical ($e_3\!\to\!u_3$),
longitudinal ($e_1\!\to\!u_1$), and lateral ($e_2\!\to\!u_2$) displacements
(evaluated on a uniform 136-point grid over $t\in[0.05,1.40]$~s,
$\Delta t=0.01$~s) at a shallow buried roadside receiver $x=[50,10,5]$~m across
three shear Mach regimes: subsonic ($M_S=c/C_S=0.5$, $c=50$~m~s$^{-1}$),
transonic ($M_S=1.2$, $c=120$~m~s$^{-1}$), and supercritical ($M_S=2.0$,
$c=200$~m~s$^{-1}$). Table~\ref{tab:softsoil-peaks} lists the exact sampled
peak amplitudes $\max_t|G_{jm}|$ and $\nu=0.45/0.25$ ratios for every panel.

\begin{table}[htbp]
\centering
\footnotesize
\caption{Sampled peak displacements $\max_t|G_{jm}|$ (in
$\mathrm{km^{-1}\,GPa^{-1}}$, uniform $\Delta t=0.01$~s over
$t\in[0.05,1.40]$~s) for the nine panels of
Fig.~\ref{fig:softsoil-poisson-mach} ($C_S=100$~m~s$^{-1}$,
$\rho=1.8$~g~cm$^{-3}$, $x=[50,10,5]$~m).}
\label{tab:softsoil-peaks}
\begin{tabular}{lccccc}
\toprule
Slot & $M_S$ & $\nu=0.25$ & $\nu=0.35$ & $\nu=0.45$ & Ratio ($0.45/0.25$) \\
\midrule
$e_3\!\to\!u_3$ & 0.5 & 841.8 & 737.5 & 638.0 & 0.758 \\
$e_3\!\to\!u_3$ & 1.2 & 2821.3 & 2860.9 & 2872.6 & 1.018 \\
$e_3\!\to\!u_3$ & 2.0 & 1603.5 & 1774.7 & 1903.6 & 1.187 \\
$e_1\!\to\!u_1$ & 0.5 & 581.4 & 527.5 & 480.8 & 0.827 \\
$e_1\!\to\!u_1$ & 1.2 & 2902.5 & 2810.4 & 2713.8 & 0.935 \\
$e_1\!\to\!u_1$ & 2.0 & 2338.3 & 2309.2 & 2293.4 & 0.981 \\
$e_2\!\to\!u_2$ & 0.5 & 894.4 & 867.7 & 841.4 & 0.941 \\
$e_2\!\to\!u_2$ & 1.2 & 8288.1 & 8218.5 & 8153.3 & 0.984 \\
$e_2\!\to\!u_2$ & 2.0 & 1392.0 & 1345.5 & 1313.2 & 0.943 \\
\bottomrule
\end{tabular}
\end{table}

Three engineering features stand out directly from
Fig.~\ref{fig:softsoil-poisson-mach} and Table~\ref{tab:softsoil-peaks}:
\begin{enumerate}
\item \emph{Transonic Mach-cone amplification:} increasing $M_S$ from $0.5$ to
$1.2$ amplifies peak sampled point-force displacement by $3.35$--$4.50\times$
for $e_3\!\to\!u_3$ and $4.99$--$5.64\times$ for $e_1\!\to\!u_1$, and by
$9.27$--$9.69\times$ for the lateral slot $e_2\!\to\!u_2$.
Neglecting horizontal braking, acceleration, or lateral wheel--soil tractions
can therefore substantially misrepresent roadside horizontal vibration (and
axial strain along roadside DAS fibers, where actual observations further
reflect finite gauge-length differencing and vector superposition of load
components).
\item \emph{Regime-dependent Poisson's ratio sensitivity in $P/SV$ slots:}
for $e_3\!\to\!u_3$, raising $\nu$ from $0.25$ to $0.45$ reduces peak
subsonic amplitude by $24.2\%$ (ratio $0.758$) as the soil stiffens against
vertical compression, but \emph{amplifies} peak amplitude by $18.7\%$ (ratio
$1.187$) at $M_S=2.0$, where the $200$~m~s$^{-1}$ load shifts from supersonic
($c>C_P$) at $\nu=0.25$ to transonic ($C_S<c<C_P$) at $\nu=0.35$ and $0.45$.
Longitudinal $e_1\!\to\!u_1$ shows a similar subsonic reduction ($-17.3\%$,
ratio $0.827$, from $\nu=0.25$ to $0.45$) with weaker transonic and
supercritical variation ($-6.5\%$ and $-1.9\%$).
\item \emph{Near-invariance of the lateral $SH$-dominated channel:} across all
three Mach regimes, $e_2\!\to\!u_2$ varies by less than $6\%$ between
$\nu=0.25$ and $\nu=0.45$ (peak ratios $0.941,0.984,0.943$), consistent with
strong dominance of the $\nu$-independent $SH$ branch over the secondary
$P/SV$ coupling in this polarization.
\end{enumerate}

\begin{figure}[htbp]
\centering
\includegraphics[width=\textwidth]{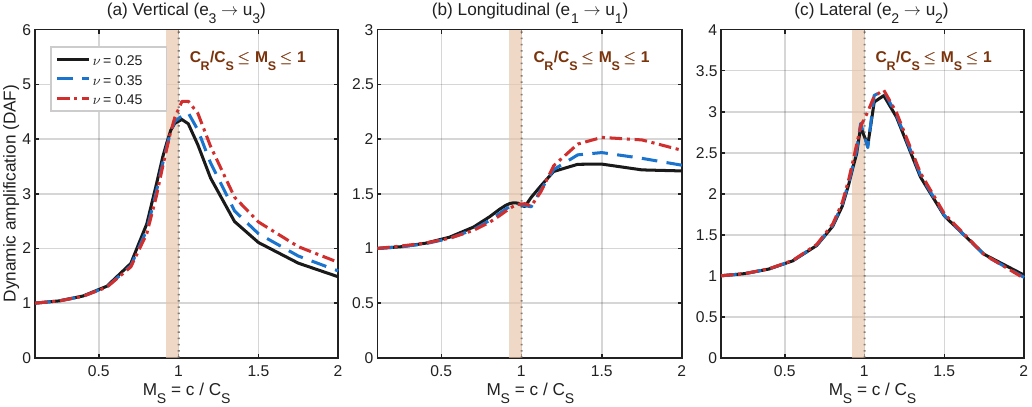}
\caption{Band-limited critical-velocity dynamic amplification factor
$\mathrm{DAF}(M_S)$ (eq.~\eqref{eq:bandlimited-daf}, evaluated over the
speed-dependent window $\mathcal{W}(M_S)$) versus shear Mach number
$M_S=c/C_S$ for the soft-soil model of Fig.~\ref{fig:softsoil-poisson-mach}
($C_S=100$~m~s$^{-1}$, $x=[50,10,5]$~m, $\nu=0.25,0.35,0.45$), computed with
midpoint sampling on regular cells, singularity-aware cell averaging near
causal interior Mach fronts ($\Delta t=0.005$~s), and $\sigma_g=0.02$-s
Gaussian smoothing. The shaded band marks the Rayleigh-to-shear speed interval
$C_R/C_S\le M_S\le 1$ ($C_R/C_S=0.919,0.935,0.949$ for $\nu=0.25,0.35,0.45$).}
\label{fig:softsoil-critical-daf}
\end{figure}

Because an idealized point force produces an integrable Mach-cone singularity
whose unsmoothed discrete maximum depends on sample placement relative to
$T_{{\rm on},s}$, band-limited dynamic amplification factors (DAFs) provide a
more stable engineering metric (dependent on receiver geometry, dimensionless
filter bandwidth $C_S\sigma_g/R$, and observation window rather than being a
material-universal constant). Figure~\ref{fig:softsoil-critical-daf} sweeps
the band-limited dynamic amplification factor,
\begin{equation}
\mathrm{DAF}(M_S)=
\frac{\max_{t\in\mathcal{W}(M_S)}|\tilde G_{jm}(t;M_S)|}
{\max_{t\in\mathcal{W}(0.10)}|\tilde G_{jm}(t;0.10)|},
\label{eq:bandlimited-daf}
\end{equation}
across a discrete 19-speed grid in $M_S\in[0.10,2.00]$ (omitting exact sonic
speed $M_S=1.00$ to avoid direct sampling at the shear-wave Mach singularity
and bracketing it at $0.975$ and $1.02$) for the same
soft-soil model ($C_S\sigma_g/R\approx 0.039$). The speed-dependent window
$\mathcal{W}(M_S)$ spans the passage interval $[t_{\rm pass}-0.60,\,t_{\rm pass}+0.60]$~s
for $M_S\le 0.40$ (archived startup-window $[0.05,1.50]$-s checks in
\texttt{daf\_\allowbreak summary.\allowbreak startup\_\allowbreak peaks} confirm that passage peaks exceed or equal
early startup peaks across all 27 cases: $1.96$--$5.36\times$ at $M_S=0.10$,
$1.12$--$2.26\times$ at $M_S=0.25$, and $1.00\times$ at $M_S=0.40$), and spans
both early body-wave arrivals and passage/Mach fronts for $M_S>0.40$. To
reduce sample-placement sensitivity across causal interior Mach-cone fronts
($c/C_f > r/x_1$ for $x_1>0$; here $r/x_1=\sqrt{1.05}\approx 1.02470$, so
$M_S=1.02$ has no causal interior tangency and uses midpoint sampling, shifting
its vertical peak by only $0.37\%$ from $4.374$ to $4.358$), ordinary cells on
the uniform $\Delta t=0.005$-s grid use midpoint samples while cells straddling
a causal Mach front use 4-point Gauss--Legendre cell averaging under the
desingularizing substitution $\tau=t_s\pm u^2$ (zero non-finite evaluations),
followed by convolution with a unit-area $\sigma_g=0.02$-s Gaussian kernel. At
transonic $M_S=1.06,\nu=0.35$, halving the grid spacing to $\Delta t=0.0025$~s
changes the filtered peaks by $0.12\%, 0.24\%, 0.28\%$ ($<0.3\%$ across all
three slots), and shifting the grid by a half step ($\Delta t/2$) changes them
by $0.15\%, 0.19\%, 2.88\%$; at $M_S=1.12$ across $\nu\in\{0.25,0.35,0.45\}$,
step-halving changes are $0.00$--$0.25\%$ (vertical), $0.05$--$0.17\%$
(longitudinal), and $0.84$--$1.42\%$ (lateral), while half-step offset changes
are $0.11$--$0.32\%$, $0.06$--$0.39\%$, and $1.95$--$2.58\%$ (archived in
\texttt{daf\_summary}).

On this 19-speed grid, all three polarizations reach their global sampled
maxima in the supershear ($M_S>1$) subset:
\begin{itemize}
\item The vertical response $e_3\!\to\!u_3$ reaches $\mathrm{DAF}=4.36$--$4.69$
just above the shear-wave speed ($4.358$ at $M_S=1.02$ for $\nu=0.25$; $4.479$
and $4.691$ at $M_S=1.06$ for $\nu=0.35,0.45$, rising smoothly with $\nu$ as
the quasi-static baseline decreases) and decays monotonically to
$1.48$--$1.75$ at $M_S=2.0$.
\item The longitudinal channel $e_1\!\to\!u_1$ generally increases through the
subsonic regime ($1.00$--$1.42$) onto a broad supershear plateau peaking at
$M_S=1.50$ with $\mathrm{DAF}=1.771$, $1.876$, and $2.015$ for
$\nu=0.25$, $0.35$, and $0.45$ ($1.71$--$1.90$ at $M_S=2.0$).
\item The lateral channel $e_2\!\to\!u_2$ peaks at $M_S=1.12$ with
$\mathrm{DAF}=3.197$, $3.255$, and $3.264$ for $\nu=0.25$, $0.35$, and $0.45$
(a $2.1\%$ spread across $\nu$, comparable to the $1.95$--$2.58\%$ lateral
half-step offset sensitivity at $M_S=1.12$, and decaying to $0.97$--$1.01$ at
$M_S=2.0$), showing that finite-bandwidth observation moderates the razor-sharp
point-force $SH$ Mach spike while preserving strong, $\nu$-insensitive
transonic amplification to within the discretization tolerance.
\end{itemize}

\FloatBarrier

\subsection{Effects of receiver burial depth and azimuth (borehole and subsurface applications)}

Because the present Cagniard--de Hoop formulation evaluates arbitrary buried
observation points $\bm{x}=(x_1,x_2,x_3)$ ($x_3>0$) directly without surface
approximations, it is naturally suited to subsurface sensing and underground
infrastructure problems: borehole seismometers and downhole vertical arrays
(which bypass weathered near-surface noise), vertical borehole or trenched
roadside distributed acoustic sensing (DAS) cables, and buried tunnels or
pipelines subjected to surface traffic or railway loads.

\begin{figure}[htbp]
\centering
\includegraphics[width=\textwidth]{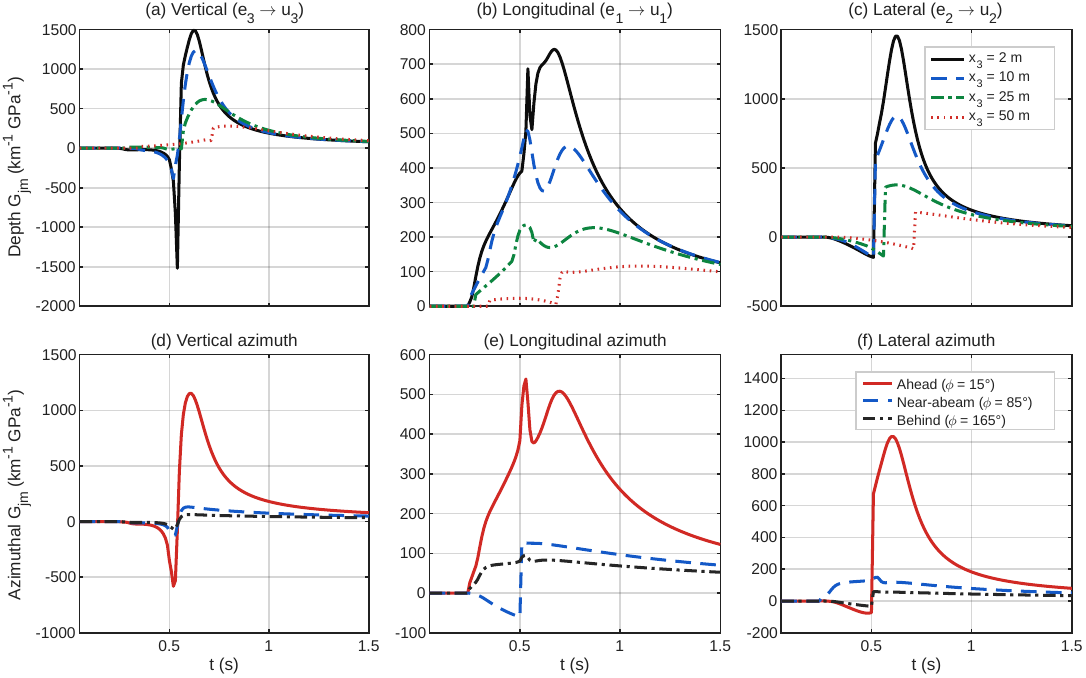}
\caption{Effect of buried receiver location on the moving-source Green tensor
$G_{jm}$ (in $\mathrm{km^{-1}\,GPa^{-1}}$) for a fast subsonic load
($M_S=0.80$, $c=80$~m~s$^{-1}$) on soft soil ($C_S=100$~m~s$^{-1}$,
$\nu=0.35$, $C_P=208.2$~m~s$^{-1}$, $\rho=1.8$~g~cm$^{-3}$). Top row: vertical
borehole depth profile at $(x_1,x_2)=(50,10)$~m for $x_3=2,10,25,50$~m.
Bottom row: azimuthal directional focusing at fixed horizontal distance $R=50$~m
and depth $x_3=5$~m for ahead ($\phi=15^\circ$), near-abeam ($\phi=85^\circ$),
and behind ($\phi=165^\circ$) receivers.}
\label{fig:buried-receiver-depth-azimuth}
\end{figure}

Figure~\ref{fig:buried-receiver-depth-azimuth} illustrates both geometric
depth decay and receiver-azimuth asymmetry for a fast subsonic moving load
($M_S=0.80$, $c=80$~m~s$^{-1}$) on the moist-clay soft-soil model
($C_S=100$~m~s$^{-1}$, $\nu=0.35$, $C_P=208.2$~m~s$^{-1}$,
$\rho=1.8$~g~cm$^{-3}$):
\begin{enumerate}
\item \emph{Vertical borehole depth profile (top row):} holding the horizontal
offset fixed at $(x_1,x_2)=(50,10)$~m and increasing receiver depth through
$x_3=2,10,25,50$~m illustrates geometric depth decay in a lossless
half-space: the Rayleigh/passage pulse broadens and peak amplitudes
$\max_t|G_{jm}|$ drop by $81.5\%$ on
$e_3\!\to\!u_3$ ($1519.9\to280.8\,\mathrm{km^{-1}\,GPa^{-1}}$), $84.3\%$ on
$e_1\!\to\!u_1$ ($743.2\to116.3$), and $87.5\%$ on $e_2\!\to\!u_2$
($1453.5\to181.4$), while body-wave ($P$ and $S$) arrivals remain crisp at
depth and shift to later times with slant distance $r$.
\item \emph{Receiver azimuth and directional asymmetry (bottom row):} holding the
horizontal radius $R=50$~m and burial depth $x_3=5$~m fixed while rotating the
receiver from ahead of the load ($\phi=15^\circ$, $x_1>0$) to near-abeam
($\phi=85^\circ$) and behind the load ($\phi=165^\circ$, $x_1<0$) demonstrates
strong directional asymmetry: peak amplitudes ahead of the moving load are
$17.0\times$ larger than behind on $e_3\!\to\!u_3$ ($1152.3$ vs.\ $68.0$),
$5.7\times$ larger on $e_1\!\to\!u_1$ ($538.8$ vs.\ $95.1$), and $17.6\times$
larger on $e_2\!\to\!u_2$ ($1035.2$ vs.\ $59.0$). This asymmetry is consistent with the joint effects of finite source
initiation, different closest approach, observation window, and moving-source
pole activation (Fig.~\ref{fig:cagniard-complex-q}): at $\phi=15^\circ$,
$T_{\rm sub}=r^2/(cx_1)\approx0.65$~s falls well inside the $1.5$-s window as
the load approaches the receiver, whereas at $\phi=85^\circ$
$T_{\rm sub}\approx7.2$~s lies far outside the window, and for $\phi=165^\circ$
($x_1<0$) the pole stays in the left half-plane and is never crossed.
\end{enumerate}

From an application standpoint, the present tensor serves as an exact
homogeneous-half-space kernel rather than a complete vehicle--track--soil
model. Realistic transportation problems additionally involve multi-axle
superposition, finite contact patches, stratified or attenuative soils
\citep{deBarrosLuco1994,HungYang2001}, and vehicle--track coupling
\citep{Kouroussis2014}. Once calibrated against the exact
homogeneous-half-space kernel (Section~\ref{sec:sam-benchmark}), wavenumber
engines such as SAM/planeFK with causal delay-and-sum extend directly to
stratified, attenuative road--soil profiles.

\subsection{Discussion and outlook}

As a forward model for transportation-induced ground vibration, the present
tensor is a causal kernel: the response to any distributed moving vehicle or
train load follows by superposing the impulse Green function $g^0_{jm}$ over
the axle force history, with the step response $G_{jm}$ and $g^0_{jm}$ related
by $(\partial_t+c\partial_{x_1})G_{jm}=g^0_{jm}$ (Section~2.1). Because the
solution is obtained directly in the time domain, it retains the onset
transients of a vehicle entering or leaving an array, which steady-state
frequency-domain treatments omit; this is the regime relevant to distributed
acoustic sensing (DAS) traffic monitoring, where roadside fibers record axial
strain, the spatial derivative of the displacement field, and where
vertical-only kernels underestimate the roadside horizontal vibration. The soft-soil amplification levels quantified here (sampled band-limited
$\sigma_g=0.02$-s dynamic amplification factors of $4.36$--$4.69$ vertical,
$1.77$--$2.02$ longitudinal, and $3.20$--$3.26$ lateral) provide reference
values against which railway and road vibration on soft soils can be assessed,
and the buried-receiver results extend the same kernel to borehole
seismometers and subsurface DAS.

A limitation of the present analysis is the assumption of an undamped elastic
half-space. Material damping can be introduced through the correspondence
principle by replacing the Lam\'e constants with complex,
frequency-dependent moduli. For example,
$\mu^*=\mu[1+2i\beta\,\mathrm{sgn}(\omega)]$ following \citet{Yang2024};
damping moves the Rayleigh pole off the real axis
and regularizes the super-critical response, which diverges in the undamped
limit. The undamped tensor derived here therefore serves as the reference
solution against which damped solvers can be calibrated, and a damped
extension of the full $3\times3$ tensor is left for future work.
\FloatBarrier

\section{Conclusions}

The present analysis supports the following conclusions:
\begin{enumerate}
\item A full moving-source surface-force Green tensor requires $P$, $SV$, and
$SH$ transformed families; the horizontal-source problem is therefore not a
trivial numerator substitution into the vertical moving-load formulas.
\item The transformed horizontal source columns are exact consequences of the
traction system and reduce consistently to a Johnson-compatible moving
representation. The implemented tensor solver is internally closed at the
reduced-variable level: transformed-column checks, family-level
transform-domain checks, reduced-total closure, linearity, and mirror parity
all pass at roundoff or near-roundoff level. The stationary-limit comparison
closes for all vertical and horizontal slots, including mixed buried
components.
\item Both the vertical and horizontal columns are verified at finite speed
across all Mach regimes. Under transform-box refinement at $c=1, s=1$, the
full-plane Laplace--Fourier inversion of the transformed columns converges to
a $\sim 2\times10^{-8}$ plateau ($e_1\!\to\!u_1$) and $9.44\times10^{-7}$
($e_2\!\to\!u_2$), with 11-digit $\Delta k$ stability and consistent closure
across $s\in\{0.5,1,2\}$ for subsonic, transonic, and supersonic speeds
($2.11\times10^{-6}$--$7.54\times10^{-3}$ across all 15 cases, worst on
transonic mixed $e_3\!\to\!u_1$ at $s=0.5$, and
$2.11\times10^{-6}$--$4.99\times10^{-6}$ on supersonic $e_1\!\to\!u_1$); a
45-case nine-slot matrix across $c=1,6,9$ and behind-source geometry achieves
a median relative error of $2.67\times10^{-5}$. Independently, a nine-slot
time-domain cross-code benchmark against the frequency--wavenumber SAM solver
with causal delay-and-sum yields $r\ge 0.99992$ ($L_2=0.12$--$1.35\%$) in the
subsonic regime ($M_S=0.25$), $r\ge 0.99935$ ($L_2=0.56$--$4.17\%$) in the
transonic regime ($M_S=1.2$), and $r\ge 0.99906$ ($L_2=1.02$--$4.72\%$) in the
supersonic regime ($M_S=2.2$) under matched $0.04$-s Gaussian low-pass
filtering.
\item Parametric soft-soil simulations ($\nu=0.25$--$0.45$,
$C_S=100$~m~s$^{-1}$) quantify strong transonic amplification (up to
$9.69\times$ in sampled point-force lateral amplitude and sampled band-limited
$\sigma_g=0.02$-s dynamic amplification factors of $4.36$--$4.69$ vertical,
$1.77$--$2.02$ longitudinal, and $3.20$--$3.26$ lateral), opposite
Poisson's-ratio trends in vertical response between subsonic and supercritical
regimes, near-invariance ($<6\%$ point-force; $2.1\%$ band-limited DAF spread,
comparable to the lateral grid-offset tolerance) of the lateral slot to $\nu$ (consistent with dominance of the
$\nu$-independent $SH$ branch), $81.5$--$87.5\%$ geometric depth decay over
borehole depths $x_3=2\to50$~m, and $5.7$--$17.6\times$ ahead-versus-behind
azimuthal asymmetry at $M_S=0.80$.
\item When source and receiver are both on the free surface ($x_3=0$), exact
Cauchy principal-value subtraction with the Sokhotski--Plemelj Rayleigh
half-residue and causal-lip pole evaluation yields a single unified
exact-$x_3=0$ Cagniard--de Hoop solver for all nine slots across subcritical
and supercritical speed regimes (away from the indicated singular fronts), with
exact mixed antisymmetry $G_{3h}=-G_{h3}$ and $O(c)$ convergence to the
Kausel--Lamb stationary tensor; direct API-connected exact-$x_3=0$ $SH$
signed-curl verification (under matched $h=0.01$ spatial differencing) achieves
$E_H=0.0030\%$ at $c/C_S=0.7$ and $E_H=0.0017\%$ ($E_3=1.66\times10^{-6}$,
zero non-finite samples) at supershear/super-Rayleigh $c/C_S=1.3$, corroborated
by shallow-buried Cagniard--de Hoop, weak-form Kausel--Volterra, and non-$SH$
$G_{33}/G_{13}$ amplitude checks, while all nine moving slots are externally
verified at buried receivers. The same formulation provides a clean homogeneous
half-space kernel for vector vehicle loads, without claiming layering,
attenuation, finite contact, or vehicle--road coupling.
\item The archived solver, convergence sequence, numerical arrays, and figure
drivers define a reproducible tensor benchmark for independent moving
wavenumber-domain codes and for later layered or attenuative extensions.
\end{enumerate}

\section*{CRediT authorship contribution statement}

\textbf{Shaoqian Hu:} Conceptualization, Methodology, Software, Validation,
Formal analysis, Visualization, Writing -- original draft, Writing -- review \&
editing.

\section*{Declaration of competing interest}

The authors declare that they have no known competing financial interests or
personal relationships that could have appeared to influence the work reported
in this paper.

\section*{Data availability}

The complete MATLAB solver, validation routines, numerical figure arrays,
convergence sequences, and figure-generation scripts are publicly available at
\url{https://github.com/ShaoqianHu/BVK-moving-green-tensor} (DOI:
\url{https://doi.org/10.5281/zenodo.25569422}, version 1.0.0). The Fortran SAM cross-code source in the archive
(\texttt{sam/src/planefk\_all.f90}) is a verbatim copy of the SAM-planeFK solver,
version 1.0.0, publicly available at
\url{https://github.com/ShaoqianHu/SAM-planeFK} (DOI:
\url{https://doi.org/10.5281/zenodo.25565957}); the archive also contains the
BVK-side driver \texttt{sam/src/sam\_moving.f90}, which evaluates the stationary
solver along the moving-source trajectory. The archive contains a documented public entry point, a minimal
example, a reproducibility driver, a provenance-preserving reference to the
external Kausel routine used for the stationary surface comparison, and the
archived SAM physical-quantity and high-speed convergence summaries. Additional
surface-limit and endpoint details are provided in the electronic supplementary
PDF \texttt{surface\_\allowbreak surface\_\allowbreak note.pdf}. All publication figures and verification matrices---including
the surface, full-plane convergence, 45-case nine-slot matrix, all-speed SAM
cross-code benchmark, soft-soil parametric and DAF studies, and
buried-receiver depth/azimuth figures---are regenerated by the scripts in the
archive \texttt{figures/} and \texttt{validation/} directories.

\section*{Acknowledgements}

Some symbolic checks reported here were carried out with Wolfram Mathematica.
The manuscript also benefited from comparison against the earlier moving-load
results of \citet{BVK99,FengZhang2020}.

\bibliographystyle{elsarticle-harv}
\bibliography{references_SDEE_2}

\appendix

\section{Reduced-family formulas for the moving vertical column}

For completeness, we summarize the reduced-family structure that underlies the
validated vertical moving-load solver and serves as the template for the full
tensor extension. In the notation of \citet{FengZhang2020}, the total response
for receiver component $j$ is split as
\begin{equation}
u_j
=
u_j^{Pc}+u_j^{Sc}+u_j^{S-Pc}+u_j^{Pl}+u_j^{Sl}+u_j^{S-Pl},
\label{eq:appendix-vertical-decomp}
\end{equation}
where the superscript `c' denotes contour terms and `l' denotes pole
contributions. This six-piece contour/pole decomposition is the computational
realization behind the four-family main-text notation $P$, $S_1$, $S_2$, and
$S\!-\!P$: the appendix keeps contour and pole pieces separate, whereas the main
text groups them by physical family. The first three terms above are contour
contributions, while the latter three arise from pole residues generated by
the contour deformation.

The contour contributions are
\begin{equation}
u_j^{Pc}
=
\frac{1}{\pi^2 \mu r}
\int_0^{p_P(t)}
H(T_P-1)\,
\Re\!\left[
\frac{\eta_\alpha E_j^{P}(p,q)}
{W \sigma \sqrt{p_P^2(t)-p^2}}
\right]_{q=q_P(t,p)}
\dd p,
\label{eq:appendix-upc}
\end{equation}
\begin{align}
u_j^{Sc}
=
\frac{1}{\pi^2 \mu r}
\Bigg\{
&\int_0^{p_S(t)}
H(T_S-1)\,
\Re\!\left[
\frac{\eta_\beta E_j^{S}(p,q)}
{W \sigma \sqrt{p_S^2(t)-p^2}}
\right]_{q=q_S(t,p)}
\dd p
\notag\\
&\quad
- H(k\sin\theta -1)\,H(t_{S,q_h}-t)
\int_{p_S(t)}^{p_{S-P}(t)}
H(T_S-1) \notag\\
&\qquad\times
\Im\!\left[
\frac{\eta_\beta E_j^{S}(p,q)}
{W \sigma \sqrt{p^2-p_S^2(t)}}
\right]_{q=q_{S-P}(t,p)}
\dd p
\Bigg\},
\label{eq:appendix-usc}
\end{align}
\begin{align}
u_j^{S-Pc}
&=
-
\frac{1}{\pi^2 \mu r}
H(k\sin\theta -1)
\int_0^{p_{S-P}(t)}
\left[H(T_{S-P}-1)-H(T_S-1)\right]
\notag\\
&\quad\times
\Im\!\left[
\frac{\eta_\beta E_j^{S}(p,q)}
{W \sigma \sqrt{p^2-p_S^2(t)}}
\right]_{q=q_{S-P}(t,p)}
\dd p.
\label{eq:appendix-uspc}
\end{align}
Note that both the pre-$S$ segment~\eqref{eq:appendix-uspc} and the post-$S$
continuation in~\eqref{eq:appendix-usc} carry the same negative sign on the
principal continued sheet of $q_{S-P}(t,p)$. The post-$S$ integral terminates
at $t=t_{S,q_h}\equiv r\sqrt{C_S^{-2}+q_h^2}$, with
$q_h=(r/(x_3 C_S))\sqrt{\sin^2\theta-C_S^2/C_P^2}$. At this time the two
bounds $p_{S-P}(t)$ and $p_S(t)$ coincide; for $t>t_{S,q_h}$ the $P$ branch
point lies on the plus branch of the phase equation and no longer bounds the
continued minus branch, so the post-$S$ segment terminates at this contact.

The corresponding reduced arrival variables are
\begin{align}
T_P &= \frac{C_P t}{r}, &
T_S &= \frac{C_S t}{r}, \\
p_P(t) &= C_P^{-1}\sqrt{T_P^2-1}, &
p_S(t) &= C_S^{-1}\sqrt{T_S^2-1},
\end{align}
and, from the $P$ branch-point condition $\eta_\alpha=0$ ($q^2=C_P^{-2}+p^2$)
substituted into the $S$-wave phase $t=Rq+x_3\sqrt{C_S^{-2}-C_P^{-2}}$,
\begin{align}
T_{S-P}
&=
T_P\left(\sin\theta+\sqrt{k^2-1}\cos\theta\right)^{-1},
\qquad
k=\frac{C_P}{C_S}, \notag \\
p_{S-P}(t)
&=
\sqrt{\left(\frac{t - x_3\sqrt{C_S^{-2}-C_P^{-2}}}{R}\right)^2 - C_P^{-2}}.
\label{eq:appendix-psp-bound}
\end{align}
The Cagniard trajectories are
\begin{align}
q_P(t,p) &=
\frac{t}{r}\sin\theta
+ i\sqrt{p_P^2(t)-p^2}\cos\theta, \\
q_S(t,p) &=
\frac{t}{r}\sin\theta
+ i\sqrt{p_S^2(t)-p^2}\cos\theta, \\
q_{S-P}(t,p) &=
\frac{t}{r}\sin\theta
- \sqrt{p^2-p_S^2(t)}\cos\theta.
\end{align}

For the vertical-column ($m=3$) pole terms in dimensionless shifted slowness
variables (scaled by load speed $c$, i.e., $q_{\rm dimless}=c\bar q$), define
$k_\alpha=c/C_P$, $k_\beta=c/C_S$, $a_{pc}=\sqrt{k_\alpha^2-1}$,
$a_{sc}=\sqrt{k_\beta^2-1}$, and the one-argument pole paths (\citet{BVK99},
eqs.~38--43; \citet{FengZhang2020}):
\begin{align}
q_P(t) &= \frac{x_2(ct-r^2/x_1)+i x_3\sqrt{(ct-x_1)^2-R_\ell^2 a_{pc}^2}}{R_\ell^2}, \\
q_S(t) &= \frac{x_2(ct-r^2/x_1)+i x_3\sqrt{(ct-x_1)^2-R_\ell^2 a_{sc}^2}}{R_\ell^2}, \\
q_{S-P}(t) &= \frac{x_2(ct-r^2/x_1)-x_3\sqrt{R_\ell^2 a_{sc}^2-(ct-x_1)^2}}{R_\ell^2}.
\end{align}
With $u=q+\tan\phi$, $\eta_\alpha^\ell=\sqrt{a_{pc}^2-u^2}$,
$\eta_\beta^\ell=\sqrt{a_{sc}^2-u^2}$, $\gamma^\ell=k_\beta^2-2-2u^2$, and
$\sigma^\ell=(\gamma^\ell)^2+4\eta_\alpha^\ell\eta_\beta^\ell(1+u^2)$, the
one-argument vertical pole numerators are
\begin{equation}
E^{P,\ell}(q) = \gamma^\ell\begin{bmatrix}1\\ u\\ \eta_\alpha^\ell\end{bmatrix},
\qquad
E^{S,\ell}(q) = \begin{bmatrix}-2\eta_\alpha^\ell\eta_\beta^\ell\\ -2\eta_\alpha^\ell\eta_\beta^\ell u\\ 2\eta_\alpha^\ell(1+u^2)\end{bmatrix},
\end{equation}
and the pole terms take the form
\begin{equation}
u_j^{Pl}
=
\frac{1}{\pi\mu}
H(T_{Pl}-1)\,
\Re\!\left[
\frac{\eta_\alpha^\ell E_j^{P,\ell}(q)}
{\sigma^\ell \sqrt{(ct-x_1)^2-R_\ell^2 a_{pc}^2}}
\right]_{q=q_P(t)},
\label{eq:appendix-upl}
\end{equation}
\begin{equation}
u_j^{Sl}
=
\frac{1}{\pi\mu}
H(T_{Sl}-1)\,
\Re\!\left[
\frac{\eta_\beta^\ell E_j^{S,\ell}(q)}
{\sigma^\ell \sqrt{(ct-x_1)^2-R_\ell^2 a_{sc}^2}}
\right]_{q=q_S(t)},
\label{eq:appendix-usl}
\end{equation}
\begin{equation}
u_j^{S-Pl}
=
\frac{1}{\pi\mu}
\mathbf{1}_{[T_{\rm on}^{\rm head},\,T_{\rm tra})}(t)\,
\Re\!\left[
\frac{\eta_\beta^\ell E_j^{S,\ell}(q)}
{i\,\sigma^\ell \sqrt{R_\ell^2 a_{sc}^2-(ct-x_1)^2}}
\right]_{q=q_{S-P}(t)},
\label{eq:appendix-uspl}
\end{equation}
where the half-open indicator $\mathbf{1}_{[T_{\rm on}^{\rm head},\,T_{\rm tra})}(t)$
takes value $1/2$ at the finite onset $t=T_{\rm on}^{\rm head}$ and vanishes
for $t\ge T_{\rm tra}$ (excluding the singular denominator zero at $t=T_{\rm tra}$).

For local self-containment, the contour-domain symbols appearing in
equations~\eqref{eq:appendix-upc}--\eqref{eq:appendix-uspc} are
\begin{align}
\eta_\alpha &= \sqrt{C_P^{-2}+p^2-q^2}, &
\eta_\beta  &= \sqrt{C_S^{-2}+p^2-q^2}, \\
\gamma      &= C_S^{-2}+2(p^2-q^2), &
\sigma      &= \gamma^2 + 4\eta_\alpha\eta_\beta(q^2-p^2), \\
W           &= (cq-\sec\phi)^2 + c^2 p^2\tan^2\phi,
\end{align}
and the pole-onset ratios are
$T_{Pl}=c t x_1/r^2$ when $r^2/x_1^2>k_\alpha^2$ (else
$T_{Pl}=(ct-R_\ell a_{pc})/x_1$), $T_{Sl}=c t x_1/r^2$ when
$r^2/x_1^2>k_\beta^2$ (else $T_{Sl}=(ct-R_\ell a_{sc})/x_1$). For supershear
motion ($c>C_S$ and $x_1>0$), the $S$-pole head-detour interval
$[T_{\rm on}^{\rm head},\,T_{\rm tra})$ (\citet{BVK99}, eqs.~41--43) has upper
endpoint $T_{\rm tra}=x_1/c+R_\ell\sqrt{C_S^{-2}-c^{-2}}$ and lower endpoint
\begin{equation}
T_{\rm on}^{\rm head} =
\begin{cases}
\dfrac{R^2}{c x_1} + x_3\sqrt{C_S^{-2}-c^{-2}-\bar q_0^2},
  & \substack{x_1/r \le C_P/c,\\[0.15em] C_S^{-2}-c^{-2}>\bar q_0^2,}\\[0.8em]
\dfrac{x_1}{c}+x_2\sqrt{C_P^{-2}-c^{-2}}+x_3\sqrt{C_S^{-2}-C_P^{-2}},
  & x_1/r > C_P/c,\\[0.8em]
\text{inactive (detour vanishes)},
  & \substack{x_1/r \le C_P/c,\\[0.15em] C_S^{-2}-c^{-2}\le\bar q_0^2,}
\end{cases}
\label{eq:appendix-head-endpoints}
\end{equation}
where $\bar q_0=x_2/(cx_1)$; the detour is inactive whenever
$T_{\rm on}^{\rm head}\ge T_{\rm tra}$ or $x_1\le0$. All buried pole formulas
above (including equation~\eqref{eq:appendix-head-endpoints}) are formulated
on the canonical half-plane $x_2\ge 0$; receivers with $x_2<0$ are reflected
to $(x_1,-x_2,x_3)$ and restored via exact isotropic mirror parity
$G(x_1,-x_2,x_3,t)=D\,G(x_1,x_2,x_3,t)\,D$ with $D=\mathrm{diag}(1,-1,1)$.
All pole terms vanish identically for $x_1\le0$.

Within the present implementation, two corrections to the moving vertical
column are particularly important. First, the pole-domain denominator must use
$\gamma^\ell(q)=k_\beta^2-2-2(q+\tan\phi)^2$, not the inverse-$k_\beta$ variant
that can be inferred from some transcriptions of the printed formulas.
Secondly, at a finite internal subsonic onset ($t=T_{\rm sub}$), the $P$ and
first-$S$ poles are activated with half weight $H(0)=1/2$ together with a
symmetric two-sided contour limit, which removes the spurious one-sample spike
at the crossing while preserving neighboring values; by contrast, physical
Mach-cone tangency fronts ($t=T_{\rm tra}$) are integrable inverse-square-root
divergences and are left unsmoothed in pointwise evaluation.

\section{Horizontal-source reduced kernels}

The horizontal tensor extension preserves the same reduced denominators,
arrival structure, and contour geometry, but replaces the source-direction
numerators. In particular, the exact transform-domain reductions show that the
horizontal contour families may be written in the same generic form as
equations \eqref{eq:appendix-upc}--\eqref{eq:appendix-uspc}, with
source-direction-specific kernels. In the present paper these formulas are the
exact internal reduced kernels used by the implementation and validated
against the transform-domain reference, reduced-total, and corrected stationary
tensor checks.

The displayed kernels are evaluated in the code through their unexpanded
transformed-column form, sharing the same square-root and Rayleigh factors
between components. This avoids cancellation introduced by separately
evaluating algebraically expanded numerator terms near a branch point or pole.

For the horizontal contour branches, the implementation uses Johnson contour
variables $(p,q)$ with
\begin{equation}
\eta_\alpha=\sqrt{C_P^{-2}+p^2-q^2},
\qquad
\eta_\beta=\sqrt{C_S^{-2}+p^2-q^2},
\qquad
\gamma=C_S^{-2}+2(p^2-q^2).
\end{equation}
The $P$-family numerators are
\begin{align}
E^{P,(1)}(p,q)
=
\begin{bmatrix}
-2\eta_\beta\!\left[-q^2+cq^3\cos\phi+p^2\tan\phi\left(cq\sin\phi+\tan\phi\right)\right]
\\[0.8em]
2\eta_\beta\!\left[(p^2+q^2)\tan\phi-cq\sin\phi\left(q^2+p^2\tan^2\phi\right)\right]
\\[0.8em]
-2\eta_\alpha\eta_\beta\!\left[-q\sec\phi+c\left(q^2+p^2\tan^2\phi\right)\right]
\end{bmatrix},
\\
E^{P,(2)}(p,q)
=
\begin{bmatrix}
2\eta_\beta\!\left[(p^2+q^2)\tan\phi-cq\sin\phi\left(q^2+p^2\tan^2\phi\right)\right]
\\[0.8em]
2\eta_\beta\!\left[-p^2+cp^2q\cos\phi+q\tan\phi\left(c(2p^2-q^2)\sin\phi+q\tan\phi\right)\right]
\\[0.8em]
2\eta_\alpha\eta_\beta\!\left[c(p^2-q^2)+q\sec\phi\right]\tan\phi
\end{bmatrix}.
\end{align}
The in-plane shear numerators used by the $S_1$, $S_2$, and $S\!-\!P$
families are the same source-direction kernels, with the three families
distinguished only by their contour segment or continuation:
\begin{align}
E^{S,(1)}(p,q)
=
\begin{bmatrix}
\dfrac{\eta_\beta\gamma\!\left[-q^2+cq^3\cos\phi+p^2\tan\phi\left(cq\sin\phi+\tan\phi\right)\right]}{p^2-q^2}
\\[1.0em]
-\dfrac{\eta_\beta\gamma\!\left[-(p^2+q^2)(cq-2\cos\phi)+c(p^2-q^2)q\cos2\phi\right]\sec\phi\tan\phi}{2(p^2-q^2)}
\\[1.0em]
\gamma\!\left[-q\sec\phi+c\left(q^2+p^2\tan^2\phi\right)\right]
\end{bmatrix},
\\
E^{S,(2)}(p,q)
=
\begin{bmatrix}
-\dfrac{\eta_\beta\gamma\!\left[-(p^2+q^2)(cq-2\cos\phi)+c(p^2-q^2)q\cos2\phi\right]\sec\phi\tan\phi}{2(p^2-q^2)}
\\[1.0em]
\dfrac{\eta_\beta\gamma\!\left[p^2-cp^2q\cos\phi+q\left(-q+c(-2p^2+q^2)\cos\phi\right)\tan^2\phi\right]}{p^2-q^2}
\\[1.0em]
-\gamma\!\left[c(p^2-q^2)+q\sec\phi\right]\tan\phi
\end{bmatrix}.
\end{align}

The separate horizontal $SH$ branch carries no Rayleigh denominator $\sigma$;
its time-domain contour integral takes the form
\begin{equation}
u_j^{SH,(m)}(t)
= \frac{1}{\pi^2\mu r}
\int_0^{p_S(t)} H(T_S-1)\,
\Re\!\left[\frac{\eta_\beta E_j^{SH,(m)}(p,q)}{W\,\sqrt{p_S^2(t)-p^2}}\right]_{q=q_S(t,p)} \dd p,
\label{eq:appendix-ushc}
\end{equation}
where the $1/c$ source normalization cancels the $c$ factor from
$(i\alpha-c^{-1})^{-1}$ so that $E^{SH,(m)}$ has dimensions of
$\mathrm{slowness}^{-1}$ and Eq.~\eqref{eq:appendix-ushc} has exact
displacement units $1/(\mu r)=\mathrm{km^{-1}\,GPa^{-1}}$:
\begin{align}
E^{SH,(1)}(p,q)
=
\begin{bmatrix}
\dfrac{p^2-cp^2q\cos\phi+q\left[-q+c(-2p^2+q^2)\cos\phi\right]\tan^2\phi}
{(p^2-q^2)\eta_\beta}
\\[1.0em]
\dfrac{\left[-(p^2+q^2)(cq-2\cos\phi)+c(p^2-q^2)q\cos2\phi\right]\sec\phi\tan\phi}
{2(p^2-q^2)\eta_\beta}
\\[1.0em]
0
\end{bmatrix},
\\
E^{SH,(2)}(p,q)
=
\begin{bmatrix}
\dfrac{\left[-(p^2+q^2)(cq-2\cos\phi)+c(p^2-q^2)q\cos2\phi\right]\sec\phi\tan\phi}
{2(p^2-q^2)\eta_\beta}
\\[1.0em]
\dfrac{-q^2+cq^3\cos\phi+p^2\tan\phi\left(cq\sin\phi+\tan\phi\right)}
{(p^2-q^2)\eta_\beta}
\\[1.0em]
0
\end{bmatrix}.
\end{align}
They vanish identically for $m=3$ and for every $u_3$ component.

For the dimensionless pole correspondence, first rescale the slowness variable
by the load speed ($q_{\rm dimless}=c\bar q$, with $q_P(t), q_S(t)$ defined in
Appendix~A) and then introduce the shifted pole variable
\begin{align}
u &= q_{\rm dimless}+\tan\phi, &
\eta_\alpha^\ell &= \sqrt{k_\alpha^2-1-u^2}, \notag\\
\eta_\beta^\ell  &= \sqrt{k_\beta^2-1-u^2}, &
\gamma^\ell      &= k_\beta^2-2-2u^2.
\end{align}
The horizontal $P$-pole numerators are
\begin{align}
E^{P\ell,(1)}(u)
=
\begin{bmatrix}
2\eta_\beta^\ell\\
2u\eta_\beta^\ell\\
2\eta_\alpha^\ell\eta_\beta^\ell
\end{bmatrix},
\qquad
E^{P\ell,(2)}(u)
=
\begin{bmatrix}
2u\eta_\beta^\ell\\
2u^2\eta_\beta^\ell\\
2u\eta_\alpha^\ell\eta_\beta^\ell
\end{bmatrix},
\end{align}
and the first-$S$ pole numerators are
\begin{align}
E^{S\ell,(1)}(u)
=
\begin{bmatrix}
\dfrac{\eta_\beta^\ell\gamma^\ell}{1+u^2}\\[0.8em]
\dfrac{u\eta_\beta^\ell\gamma^\ell}{1+u^2}\\[0.8em]
-\gamma^\ell
\end{bmatrix},
\qquad
E^{S\ell,(2)}(u)
=
\begin{bmatrix}
\dfrac{u\eta_\beta^\ell\gamma^\ell}{1+u^2}\\[0.8em]
\dfrac{u^2\eta_\beta^\ell\gamma^\ell}{1+u^2}\\[0.8em]
-u\gamma^\ell
\end{bmatrix}.
\end{align}
The dimensionless shifted-variable pole formulas above ($p,q\to cp,cq$)
document the algebraic correspondence with the reduced vertical
Johnson/\citet{FengZhang2020} kernels. For general speeds $c>0$ (subsonic,
transonic, and supersonic) and $x_1>0$, the horizontal moving-source pole
assembly is evaluated uniformly from the generalized BVK99 Cagniard
source-pole residues (including $P$, $SV$, and $SH$) together with the
supershear $S$-pole head detour for $c>C_S$. Define
\begin{equation}
T_{\rm sub}=\frac{r^2}{c x_1},\qquad
\bar q_0=\frac{x_2}{c x_1},\qquad
a_f^2=C_f^{-2}-c^{-2},\qquad f\in\{p,s\},
\end{equation}
with family onset $T_{{\rm on},f}=T_{\rm sub}$ when $r^2/x_1^2>c^2/C_f^2$ and
Mach-cone onset $T_{{\rm on},f}=\Re(x_1/c+R_\ell\sqrt{a_f^2})$ otherwise. For
$t\ge T_{{\rm on},f}$,
\begin{align}
\bar q_f(t)
&=\frac{x_2(t-T_{\rm sub})+i x_3
\sqrt{(t-x_1/c)^2-R_\ell^2a_f^2}}{R_\ell^2},\\
\dot{\bar q}_f(t)
&=\frac{x_2+i x_3(t-x_1/c)/
\sqrt{(t-x_1/c)^2-R_\ell^2a_f^2}}{R_\ell^2}.
\end{align}
At the moving pole,
\begin{equation}
\alpha_\ell=-\frac{i}{c},\qquad
\beta_{\ell,f}=-i\left[\bar q_f(t)+\bar q_0\right].
\end{equation}
Writing the transformed columns from Section~\ref{sec:transformed-columns} as
$\mathcal N^{P,(m)}$, $\mathcal N^{SV,(m)}$, and
$\mathcal N^{SH,(m)}$, the generalized central pole contributions are
\begin{align}
u_j^{P\ell,(m)}
&=-\frac{H(t-T_{{\rm on},p})}{\pi\mu c}
\Im\!\left[
\frac{\mathcal N_j^{P,(m)}(\alpha_\ell,\beta_{\ell,p})}
{\mathcal R(\alpha_\ell,\beta_{\ell,p})}
\dot{\bar q}_p(t)\right],\\
u_j^{S\ell,(m)}
&=-\frac{H(t-T_{{\rm on},s})}{\pi\mu c}
\Im\!\left[\left\{
\frac{\mathcal N_j^{SV,(m)}(\alpha_\ell,\beta_{\ell,s})}
{\mathcal R(\alpha_\ell,\beta_{\ell,s})}
+\mathcal N_j^{SH,(m)}(\alpha_\ell,\beta_{\ell,s})
\right\}\dot{\bar q}_s(t)\right].
\end{align}
For supershear motion ($c>C_S$ and $x_1>0$), the additional $S$-pole head
detour (\citet{BVK99}, eqs.~41--43) is evaluated on its real segment
$T_{\rm on}^{\rm head}\le t<T_{\rm tra}$ (with endpoints given in
equation~\eqref{eq:appendix-head-endpoints}) using the lower $P$-branch lip
$\eta=-i|\eta|$ and positive $\zeta$; the $SH$ column has no $P$ branch cut
and contributes identically zero imaginary part on this detour. For $x_1\leq0$
all source-pole contributions are zero. At a finite internal crossing
($t=T_{\rm sub}$), the implementation uses $H(0)=1/2$ and a symmetric
two-sided contour limit, whereas physical Mach-cone tangency fronts
($t=T_{{\rm on},f}$ with $r^2/x_1^2<c^2/C_f^2$) are integrable singularities
left unsmoothed in pointwise evaluation (regularized by finite-width filtering
or cell integration in band-limited comparisons).

The separate horizontal $SH$ contour branch has no Rayleigh denominator and
vanishes identically for $m=3$ and for all $u_3$ responses. Including the
appropriate contour and pole pieces, the total horizontal response is
described by
\begin{equation}
u_j^{(m)}
=
u_j^{P,(m)}
+u_j^{S_1,(m)}
+u_j^{S_2,(m)}
+u_j^{S-P,(m)}
+u_j^{SH,(m)}.
\label{eq:appendix-horizontal-total}
\end{equation}

The practical value of the appendix formulas is twofold. First, they make the
relationship between the present full-tensor formulation and the earlier vertical
moving-load literature explicit. Secondly, they define the exact reduced
families that can be reused as internal benchmark targets in later moving
wavenumber-domain developments without requiring direct access to the full
transform-domain derivation. The mixed-index orientation identities used by
the stationary oracle are independently recorded in the accompanying symbolic
derivation script.

\end{document}